%% file: main.tex
\documentclass[conference,compsoc]{IEEEtran}
\usepackage[T1]{fontenc}
\usepackage[utf8]{inputenc}
\usepackage{xcolor}
\usepackage{colortbl} 

\usepackage{amsmath}
\usepackage{array}
\usepackage{booktabs}
\usepackage{tabularx}
\usepackage{xurl}
\usepackage[backend=biber,style=ieee,sorting=none]{biblatex}

\usepackage{fontawesome5}
\usepackage{hyperref}
\hypersetup{
  colorlinks,
  linkcolor={green!80!black},
  citecolor={red!70!black},
  urlcolor={blue!70!black}
}
\usepackage{listings}
\makeatletter
\AtBeginDocument{%
  \let\lst@IEEEmakecaption\lst@makecaption
  \def\lst@makecaption#1#2{\lst@IEEEmakecaption{#1}{#2}\vskip 4pt}}
\makeatother
\usepackage{tikz}
\usepackage{tikzpeople}
\usetikzlibrary{bending}

\definecolor{midnight}{rgb}{0.1,0.1,0.44}

\newcommand{\ml}[1]{\textcolor{red}{#1}}

\newcommand{\CC}{Controller}
\newcommand{\CCs}{C}
\newcommand{\PP}{Processor}
\newcommand{\PPs}{P}
\newcommand{\AP}{Authorization Point}
\newcommand{\APs}{AP}
\newcommand{\VV}{Message}
\newcommand{\VVs}{M}
\newcommand{\UU}{Subject}
\newcommand{\UUs}{U}
\newcommand{\JJ}{Judge}
\newcommand{\JJs}{J}

\newcommand{\wf}[1]{\textbf{\texttt{#1}}}

\newlength{\wfpartywidth}

\title{Proof of Consent}

\author{
  \IEEEauthorblockN{
    David Schmid
  }
  \IEEEauthorblockA{
    ETH Zürich
  }
  \and
  \IEEEauthorblockN{
    Mihael Liskij
  }
  \IEEEauthorblockA{
    ETH Zürich
  }
  \and
  \IEEEauthorblockN{
    François Hublet
  }
  \IEEEauthorblockA{
    ETH Zürich
  }
  \and
  \IEEEauthorblockN{
    David Basin
  }
  \IEEEauthorblockA{
    ETH Zürich
  }
}

\begin{document}

\maketitle
\AddToHook{para/begin}{\looseness=-1}

\begin{abstract}
  Email is one of the most widely used open communication protocols,
  making it a prime target for abuse. To defend against fraudulent or
  unsolicited communication, current email filters probabilistically
  assess message content and sender reputation. Such filters
  inevitably accept unwanted emails and reject desired ones. A way out
  of this problem is to require email to carry a proof of the
  recipient's consent to accept email from the sender. This proof
  simultaneously solves a second problem, the need to demonstrate
  consent in a non-repudiable way as required by, e.g., the GDPR and
  the ePrivacy Directive (ePD).

  In this paper, we propose a Proof of Consent (PoC) protocol that
  ensures recipients accept communications only from senders to whom
  they have granted consent for specific purposes. It also gives
  senders non-repudiable evidence of the received consent. We derive
  protocol requirements directly from the GDPR and ePD and use Tamarin
  to formally verify that our PoC protocol fulfills them. We then
  refine our PoC protocol for email communication and prove that this
  refined variant satisfies the same requirements. We implement our
  email protocol using two practically relevant approaches to consent
  storage: email-client vCards and OAuth. Our implementation is
  backwards-compatible with existing email infrastructure and can be
  deployed without buy-in from major email providers. Our evaluation
  shows that our PoC protocol for email is practical, incurs low
  overhead, and provides demonstrable compliance with privacy
  regulations.
\end{abstract}

\section{Introduction}
\label{sec:introduction}


Email is the most common form of open internet communication and a
prime target of abuse. In 2024, the Federal Trade Commission (FTC)
reported that email was the most frequent contact method for fraud,
comprising 25\% of the U.S. fraud reports that name a contact
method~\cite[p.~12]{ftc-sentinel-2024}. The losses reported in this
category totaled \$502
million~\cite[p.~12]{ftc-sentinel-2024}. Besides criminal activity,
malicious or negligent marketers often send unsolicited email that
creates unnecessary work for users and can violate privacy
laws. Unsolicited marketing email is a widespread phenomenon, with
\citeauthor{kubicekCheckingWebsitesGDPR2022}~\cite{kubicekCheckingWebsitesGDPR2022}
finding that 17.7\% of analyzed services in the European Union (EU)
send marketing email without consent.


Email providers currently employ a range of methods to reduce email
abuse and distinguish unwanted email, such as spam and phishing, from
legitimate email~\cite{sakaSoKGroupingSpam2025a}. Most methods use the
email's content and contextual information, for example, the sender's
reputation or sending pattern, to decide whether to accept or reject
an email or to mark it as potential spam. Such stochastic approaches
may result in users missing important email or receiving spam or
phishing messages in their inbox without a warning. Given the enormous
volume of electronic mail (over 300 billion emails per day in
2024~\cite{EmailsSentDay}), even the 99.9\% spam recall rate claimed
by Gmail~\cite{google-spam-blocking-percentage} means that users are
repeatedly exposed to malicious content, with many eventually
succumbing to phishing and related
abuses~\cite{phishing-organizations}.

Beyond the risks inherent to probabilistic classifiers, content-based
filtering is a challenging task. Sophisticated email fraud emulates
the content and form of legitimate communication, for example, by
posing as `follow-up' messages~\cite{GlobalPhishingEmailCategories}.
Imposing email authentication obligations on bulk
senders~\cite{NewGmailProtections2023,EmailSenderGuidelines} prevents
direct impersonation attacks, but does not hinder unsolicited
communication or fraud if the sender themselves engages in deceptive
practices.


We identify a core issue common to fraudulent and unsolicited email
that we believe is the key to solving both problems: email providers
lack evidence that an email's sender obtained the recipient's consent
prior to sending them an email. That is, they lack a \emph{Proof of
  Consent} (PoC). Without a PoC, existing email filters can only rely
on fuzzy classifiers to decide if an email is desired, leaving the
door open for malware, phishing, and unsolicited marketing to get
accepted. Concurrently, honest email senders lack the ability to
demonstrate that they collected consent prior to sending.

In this paper, we design and formally verify a general
Proof-of-Consent protocol that addresses this gap. Our protocol
provides guarantees grounded in consent, purpose-based usage, and
due-diligence requirements as described in the General Data Protection
Regulation (GDPR) and the ePrivacy Directive (ePD). From the
recipient's view, our PoC protocol provides a decision procedure for
whether incoming communication is covered by consent for its stated
purpose and provides users with non-repudiable evidence to report senders
that use inaccurate purposes to regulators. From the sender's view, it
guarantees that no consented communication is dropped by the protocol
and provides a proof that consent has been duly collected prior to
sending. In line with good operational practices and applicable law,
it additionally supports delegation to third-party services and
consent revocation. We formalize these properties and prove them using
the Tamarin prover~\cite{basin2025modeling} under an active network
adversary that can corrupt senders and recipients.

Focusing on email communication, we adapt our general PoC protocol and
show how to implement it in the email context using a lightweight
approach that combines consent storage, custom email headers, and an
open-source email client extension. The consent storage comes in two
flavors: as client-side allowlists and as OAuth-based grants. The
latter we believe to be of interest to organizations that already use
OAuth. Moreover, our implementation is provider-agnostic,
backwards-compatible with legacy email, and incurs low memory
and runtime overhead. It supports both unidirectional and
bidirectional communication, for example, organization-to-customer and
user-to-user communication, respectively. These characteristics
significantly lower the bar for adoption by privacy-conscious senders
and their customers, even without buy-in from major email
providers. Since the system assumptions and threat model of email
communication differ from the general PoC model in which we develop
our PoC protocol, we provide a separate Tamarin model and proofs of
the same properties applied to email.

In summary, we make the following contributions:
\begin{enumerate}[\IEEEsetlabelwidth{4)}\IEEElabelindent=0pt]
\item We classify the main legal and functional constraints
  for consent-aware digital communication, drawing on the main roles
  and requirements defined in the GDPR. Based on this analysis, we
  derive four compliance requirements and six main workflows that any
  Proof-of-Consent (PoC) protocol should support
  (Section~\ref{sec:problem-setting}).
\item We present our general PoC protocol implementing these
  workflows, formalize the requirements, and model the protocol in the
  Tamarin prover, showing that it satisfies the stated requirements
  (Section~\ref{sec:proof-cons-prot}).
\item We present a specialized PoC protocol designed for consent-aware
  email and formally prove that it satisfies the same requirements as
  the general protocol (Section~\ref{sec:poc-emails}). Perhaps
  surprisingly, we discover that the standard double opt-in approach
  currently used by marketers fails to satisfy our requirements.
\item We implement our PoC for email protocol, consisting of an
  open-source Thunderbird extension, an OAuth consent server, and a
  newsletter server that supports both consent stores. Our evaluation
  shows that it incurs low memory and runtime overhead
  (Section~\ref{sec:evaluation}).
\end{enumerate}

The final sections of this paper discuss limitations
(Section~\ref{sec:discussion}) and related work
(Section~\ref{sec:related-work}). There exists considerable prior work
on email authorization and filtering and on consent and purpose-based
enforcement, but neither line of work solves our problem
(Table~\ref{tab:related-work}). Allowlists and other email
authorization systems only decide if a \emph{sender} can reach a
recipient. They attach no purpose to email and produce no evidence
that a third party can check. A sender that is on the list can misuse
its access without consequence, and an honest sender cannot show that
it has consent. Consent and purpose-based enforcement mechanisms, in
turn, help a sender that wishes to comply with the law to do so, but a
malicious sender will simply not use them. In our setting, any sender
or recipient may misbehave. To the best of our knowledge, PoC is the
first protocol that enforces consent per purpose at the recipient,
guarantees delivery of consented email, and gives both sides evidence
that a third party can verify, while remaining backwards-compatible
with existing email. It is also the first such protocol with
machine-checked proofs against an active adversary. All our code is
open-source and available online at
\url{https://github.com/Mihaell/Proof-of-Consent}.

\section{Problem Setting}
\label{sec:problem-setting}
We start by briefly reviewing the legal framework for consent in email
communication defined by European law, identifying relevant roles,
interactions, and high-level requirements. Based on these
requirements, we informally define the proof-of-consent (PoC) problem,
state the requirements any PoC protocol must satisfy, the workflows it
must support, and a threat model. The requirements are formalized as
trace properties in Section~\ref{sec:form-secur-prop}. Together, these
form a specification that we realize in the later sections.

\subsection{The EU's Legal Framework for Email Consent}

In the EU, the ePrivacy Directive (ePD)~\cite{ePD2002} and
General Data Protection Regulation (GDPR)~\cite{GDPR2016} both regulate email communications. Together, these laws
define one of the most stringent data-protection
regimes globally~\cite{Rustad2019}.

The GDPR regulates interactions between three categories of agents:
data subjects, i.e., natural persons whose personal data is being
processed; data controllers, i.e., entities that are legally
responsible for processing user data; and data processors, which are
subcontractors of the data controllers that process the data subjects'
data on the controller's behalf.  The GDPR protects only
\emph{personal} data, which is data that relates to an ``identified or
identifiable person''~\cite[Art 4(1)]{GDPR2016}.  EU officials have
clarified early on that they expect many email addresses that identify
their owner (e.g., ``johnsmith@gmail.com'') to directly fall under
this definition, while other pseudonymous email addresses (e.g.,
``flower234@gmail.com'') should also be considered personal data if
additional information can be used to single out an individual to whom
they belong~\cite{Jourova2018}. Legal scholars have underlined that
mail addresses generally fall within the GDPR's scope; see,
e.g.,~\cite[Art 4, m.n. 14]{Paal2021}.

The GDPR specifies that personal data must be processed ``lawfully,
fairly and in a transparent manner in relation to the data
subject''~\cite[Art 5(1)(a)]{GDPR2016}, which rules out fraudulent or
otherwise misleading practices. Additionally, the GDPR requires the
collection of personal data to be bound to ``specified, explicit and
legitimate purposes'' and prohibits further processing of data ``in a
manner that is incompatible with those purposes''~\cite[Art
5(1)(b)]{GDPR2016}.  At collection time, the controller must clearly
assert its identity, the purposes of processing, and disclose any
other parties or categories of parties, including potential
processors, to whom the collected data may be communicated~\cite[Art
13(1)]{GDPR2016}.  In the GDPR, one legal ground for
data processing is prior user consent for one or more specific
purposes~\cite[Art 6(1)(a)]{GDPR2016}. Consent is defined as a
``freely given, specific, informed and unambiguous indication of the
data subject's wishes''~\cite[Art 4(11)]{GDPR2016} and must be
revocable at any time~\cite[Art 7(3)]{GDPR2016}. The GDPR further
requires controllers relying on consent to be able to demonstrate that
they indeed collected users' consent~\cite[Art 7(1)]{GDPR2016}.  While
there are other legal bases for data processing under the GDPR,
obtaining user consent for the specific purposes of processing
gives users direct control and controllers evidence that they can
present.

The EU's ePD defines specific requirements for emailing ``for the
purposes of direct marketing.'' It defines an opt-in obligation for
all such emails~\cite[Art 13(1)]{ePD2002}, unless they are sent ``for
direct marketing of [the controller's] own [...] products or services
[similar]'' to products already sold to the data subject, and an
opt-out is available~\cite[Art 13(2)]{ePD2002}.  Moreover, marketing
emails that misrepresent the identity of the sender are
prohibited~\cite[Art 13(4)]{ePD2002}. This opt-in requirement
contrasts with the less stringent opt-out enshrined, e.g., in
U.S. federal law. In the U.S., the CAN-SPAM Act prohibits
unsolicited commercial email only after data subjects (called
``recipients'') have explicitly asked the sender to desist from
sending~\cite[Sec. 5
§4]{can-spam-act-2003}. 

In summary, controllers can proceed as follows to meet the GDPR's and
ePD's main consent-related requirements for email: (a) prior to
sending any email, controllers collect data subjects' consent to
receive email for one or several purposes (e.g., direct marketing,
news, etc.), disclosing parties (including processors) to whom the
email address may be communicated; (b) they send emails (or have
processors send emails on their behalf) only to users who consented,
ensuring that the content of these emails conforms to the agreed-on
purposes and providing an `unsubscribe' link; 
(c) they register opt-outs and,
without undue delay, stop sending emails to data subjects who opted
out. Such an approach also satisfies the weaker opt-out requirement of
regulations such as the CAN-SPAM Act.

\subsection{Problem Definition}
\label{sec:problem-definition}

We define the \emph{Proof of Consent} (PoC) problem informally as
follows: Given interactions between entities, individuals and
organizations, where each entity can consent to receive messages from
other specific entities and for specific purposes, can we design a
system that enforces these consent preferences in an adversarial
setting? To make the problem statement concrete, we define the roles,
properties, and workflows we require from a PoC solution, and then
describe our adversary model and general assumptions. We immediately
note that hiding message contents is an orthogonal problem to our PoC
problem definition and can be addressed by combining PoC with
end-to-end encryption.

We consider three roles, each corresponding to a similarly named GDPR
concept: the \textbf{\CC{}} (\CCs{}), the \textbf{\PP{}} (\PPs{}), and
the \textbf{\UU{}} (\UUs{}). The datum whose communication motivates
the use of the protocol---typically, an email---is generically
referred to as a \textbf{\VV{}} (\VVs{}) whose content should match a
purpose fixed during a negotiation between the \UU{} and \CC{}. In
addition to the three GDPR roles, we consider an \textbf{\AP{}}
(\APs{}) that enforces the \UU{}'s consent preferences and a
\textbf{\JJ{}} (\JJs{}) that serves as an external compliance
authority and represents a trustworthy real-world entity, for example,
a national data protection authority (DPA). The \AP{} manages consent
negotiation on the \UU{}'s behalf and determines if \VV{}s should be
accepted based on the \UU{}'s preferences. The \JJ{} looks at \VV{}s
and other evidence to decide if consent was misused.

\textbf{Requirements.} Two requirements arise naturally from our analysis
of the EU's legal framework:
\begin{description}[\IEEEsetlabelwidth{\textbf{CD}}\IEEElabelindent=0pt]
\item[\textbf{CP}] \textbf{Consent and purpose-limitation.} Whenever a
  \UU{}'s \AP{} accepts a \VV{}, the \VV{} was sent on a \CC{}'s
  behalf who has obtained the \UU{}'s consent to receive \VV{}s for
  the \VV{}'s declared purpose, and this consent has not been revoked.
\item[\textbf{CD}] \textbf{Consent demonstration.} For every \VV{}
  they send, the \CC{} and \PP{} can present a proof, acceptable to
  the \JJ{}, of the recipient's prior consent for the \VV{}'s
  purpose.
\end{description}
Purposes are use-case specific and left unconstrained.

Two further requirements are functional duals of \textbf{CP} and
\textbf{CD} and they ensure that their guarantees are precise:
\begin{description}[\IEEEsetlabelwidth{\textbf{DG}}\IEEElabelindent=0pt]
\item[\textbf{DG}] \textbf{Delivery guarantee.} A well-formed,
  authenticated \VV{} sent by a \CC{} to whom a \UU{} gave, and did
  not revoke, consent for the \VV{}'s purpose is never
  rejected by the \UU{}'s \AP{}.
\item[\textbf{CA}] \textbf{Consent authenticity.} Whenever a \JJ{}
  concludes that a \UU{}'s consent was abused by a \VV{} that the
  \UU{} received and whose content does not match its purpose, then
  the \CC{} or the \PP{} that sent the \VV{} is corrupt.
\end{description}
Informally, \textbf{DG} asserts that \VV{}s that comply with
\textbf{CP} are not blocked. This is something standard message
filters lack, since these sometimes drop wanted messages. \textbf{CA}
ensures that, when a \JJ{} believes consent was abused, a party
responsible for the \VV{} is indeed corrupt. In practice, requirements
\textbf{CP} and \textbf{CA} primarily protect \UU{}s against malicious
\CC{}s and \PP{}s, while requirements \textbf{CD} and \textbf{DG}
protect \CC{}s and \PP{}s against malicious \UU{}s and external
parties. \textbf{CA} also indirectly benefits a \CC{} and its
\PP{} when both are honest, since the \JJ{} never blames them.

Additional desiderata (i.e., informal requirements) for a concrete
deployment include \textbf{backwards-compatibility (BC)} with existing
communication protocols, \textbf{simplicity of deployment (SD)} and
implementation, \textbf{runtime performance (RP)}, and support for
\textbf{unilateral adoption (UA)} by privacy-aware \CC{}s. We discuss
these in Section~\ref{sec:inform-requ}.

\textbf{Workflows.} We argue that a PoC protocol must satisfy the above
requirements while providing six workflows:
\begin{description}[\IEEEsetlabelwidth{\wf{delegate}}\IEEElabelindent=0pt]
\item[\wf{delegate}]
  The \CC{} authorizes a \PP{} to send \VV{}s to \UU{}s on their behalf.
\item[\wf{request}] Standard double-opt-in consent
  negotiation: the \CC{} sends a consent request (for example,
  through an email) to the \UU{}.
\item[\wf{offer}] Reverse consent negotiation: the \UU{}
  directly contacts the \CC{} to give consent.
\item[\wf{send}]
  The \PP{} sends the \UU{} a \VV{}.
\item[\wf{revoke}]
  The \UU{} revokes some previous consent.
\item[\wf{report}] The \UU{} claims a received \VV{} is non-compliant
  (e.g., its content does not reflect its claimed purpose) and sends
  it to the \JJ{} for verification.
\end{description}

The need for \wf{delegate}, \wf{request}/\wf{revoke} and \wf{send} is
straightforward given the problem statement and legal constraints.  In
particular, \wf{request} reflects a double-opt-in best practice and
\wf{revoke} the GDPR's right to consent revocations. We require
\wf{offer} for two reasons. First, it facilitates the use of PoC in
many common scenarios: a user writing to a support address to open a
case or making a booking should not require additional round trips to
consent. Second, this workflow's existence makes it easier to
establish two-way user-to-user consent. Similar to introductory
messages in instant messaging, user $A$ can simultaneously send an
\wf{offer} and a \wf{request} to $B$ to provide consent for $B$ to $A$
communication while also asking $B$ to provide consent for $A$ to $B$
communication. The \wf{report} requirement mitigates the main
limitation of automated consent checks: the consistency between a
\VV{}'s content and purpose cannot always be assessed with
certainty. Hence, non-compliant \VV{}s must be handled differently. We
envision the reporting of non-compliant \VV{}s, possibly backed by
trusted AI purpose classifiers, as a solution to strengthen
accountability.


\textbf{Use cases beyond the GDPR.} While the GDPR regulates only
\emph{personal} data, consent requirements also help fight unwanted
email in contexts when messages are directed to organizations rather
than individuals, e.g., a support desk.  In particular, PoC can help
employees distinguish existing from new contacts, thus reducing the
attack surface for fraud and phishing.
Table~\ref{tab:interaction-types} lists various examples grouped by
the type of entity, individual or organization, that gives
(\emph{grantor}) or receives (\emph{grantee}) consent. In the first
two rows, the grantor is an individual and their address is personal
data~\cite[Art 4(1)]{GDPR2016}. In the last two rows, the grantor is
an organization and, since it is not a natural person, it is not
considered a data subject under the GDPR~\cite[Art
4(1)]{GDPR2016}. Still, if the correspondence involves data about a
natural person, the GDPR regulates its use.


Another argument for applying PoC broadly is practicality. A PoC
framework that applies only to interactions covered strictly by the
GDPR needs a way to determine whether an incoming \VV{} falls under
the GDPR. We avoid this problem by requiring consent for all types of
interactions.

\begin{table}[t]
  \centering
  \footnotesize
  \setlength{\tabcolsep}{4pt}
  \renewcommand{\arraystretch}{1.1}
  \caption{Communication examples. `Maybe' = GDPR applies
    only if the communication itself involves personal data.}
  \label{tab:interaction-types}
  \begin{tabular}{@{}>{\raggedright\arraybackslash}p{3.2cm}p{1.2cm}ll@{}}
    \toprule
    \textbf{Examples} & \textbf{GDPR applies} & \textbf{Grantor} & \textbf{Grantee} \\
    \midrule
    Newsletter; medical records & Yes   & Individual   & Organization  \\
    Private sales                                     & Yes   & Individual   & Individual    \\
    \midrule
    Support request; job application; press enquiry   & Maybe & Organization & Individual    \\
    Legal or procurement correspondence; invoicing    & Maybe & Organization & Organization  \\
    \bottomrule
  \end{tabular}
\end{table}

\textbf{Summary.} Taken together, the requirements and workflows
provide a general \emph{specification} that a PoC protocol must
satisfy. Table~\ref{tab:overview-table} shows the most relevant legal
reference for each requirement and the protocol property that
formalizes it.  Both the formalization and the additional
$\textbf{EX}_x$ requirements will be discussed in
Section~\ref{sec:form-secur-prop}.  In the remainder of the paper, we
present two realizations of this specification: a general PoC protocol
in Section~\ref{sec:proof-cons-prot} with signed \VV{}s, and a PoC
protocol for email in Section~\ref{sec:poc-emails} that relies on the
existing email infrastructure and the web PKI to avoid additional
cryptography. We present the PoC protocol for email with two backends
for storing consent, a vCard-based one and an OAuth-based one. We
formally show that both satisfy the properties from
Table~\ref{tab:overview-table}.

\begin{table}[t]
  \centering
  \footnotesize
  \setlength{\tabcolsep}{4pt}
  \renewcommand{\arraystretch}{1.1}
  \caption{Requirements, properties, and legal references.}
  \label{tab:overview-table}
  \begin{tabularx}{\linewidth}{@{}ll>{\raggedright\arraybackslash}X@{}}
    \toprule
    \textbf{Requirement} & \textbf{Protocol property} & \textbf{Legal reference} \\
    \midrule
    \textbf{CP} & $\mathtt{consent\_purpose}$ & GDPR Art 5(1)(a,b), 6(1)(a), 7(3); ePD Art 13(1) \\
    \textbf{CD} & $\mathtt{consent\_demonstration}$ & GDPR Art 7(1) \\
    \textbf{DG} & $\mathtt{delivery\_guarantee}$ & --- \\
    \textbf{CA} & $\mathtt{consent\_authenticity}$ & ePD Art 13(4) \\
    \midrule
    \textbf{EX}$_{\mathtt{delegate}}$ & $\mathtt{exists\_delegate}$ & GDPR Art 13(1), 28 \\
    \textbf{EX}$_{\mathtt{request}}$ & $\mathtt{exists\_request}$ & ePD Art 13(1) \\
    \textbf{EX}$_{\mathtt{offer}}$ & $\mathtt{exists\_offer}$ & --- \\
    \textbf{EX}$_{\mathtt{send}}$ & $\mathtt{exists\_send}$ & --- \\
    \textbf{EX}$_{\mathtt{revoke}}$ & $\mathtt{exists\_revoke}$ & GDPR Art 7(3) \\
    \textbf{EX}$_{\mathtt{report}}$ & $\mathtt{exists\_report}$ & GDPR Art 5(2) \\
    \bottomrule
  \end{tabularx}
\end{table}

\subsection{Adversary Model and Assumptions}
\label{sec:adversary-model}

We consider an active network adversary with full control over network
communication, i.e., reading, writing, replaying, modifying, and
dropping messages. The adversary's primary goal is to make a \UU{}
receive an unwanted \VV{} while avoiding blame. Moreover, the
adversary can, at any point in time, corrupt initially honest \CC{}s,
\PP{}s, or \UU{}s, and it can freely deviate from the protocol, e.g.,
by sending \VV{}s with an unauthorized purpose. In addition to
exploiting the \UU{}, the adversary may try to accuse an honest \CC{}
of being malicious in order to damage their reputation or embroil them
in legal issues. It may do so by pretending to receive an unwanted
\VV{} from a \CC{} after granting them consent.

We consider availability to be out of scope and assume that it is
handled using standard mechanisms like replication or retries. While
\VV{}s can always be dropped by outside influence, for example, an
unstable network or a legacy spam filter of a provider that does not
support PoC, \textbf{DG} still holds if the protocol guarantees that a
\VV{} is never dropped \emph{due to the protocol itself}. This is
equivalent to considering the protocol's properties when messages are
sent over reliable channels.

Lastly, we assume that each \UU{} is provisioned with an \AP{}, which can be
a third-party service or a local tool (in
Section~\ref{sec:poc-emails}, an email client is used).
We assume that each \AP{} is
honest from its \UU{}'s perspective and that the \AP{} receives and filters
all of the \UU{}'s \VV{}s.
\JJ{}s, representing trustworthy real-world authorities, are
also assumed to be honest.

\section{A General PoC Protocol}
\label{sec:proof-cons-prot}

In this section, we present a \emph{general} Proof-of-Consent (PoC)
protocol where the proof of consent is a token sent with the
\VV{}. The protocol enables a \UU{} to issue a cryptographic proof of
consent to a \CC{} that permits the \CC{} to send \VV{}s to the \UU{}
for a specific purpose. Upon receiving a \VV{}, the \UU{}'s \AP{} can
verify the proof and decide whether to accept the \VV{} or not. We
model and analyze the protocol in Tamarin~\cite{basin2025modeling} and
formalize and prove the four compliance requirements \textbf{CP},
\textbf{CD}, \textbf{DG}, \textbf{CA} from
Table~\ref{tab:overview-table} as trace properties. Additionally, we
prove six existence requirements, which we denote by \textbf{EX}$_W$
in the table, where each shows that the corresponding workflow $W$ of
the protocol is executable.

The general nature of the protocol makes it easy to formally model and
verify, but also requires a relatively large amount of cryptography.
Moreover, all parties must adopt the protocol for it to work, thereby
breaking backwards compatibility. We show how to avoid the overhead
and ensure backwards compatibility in Section~\ref{sec:poc-emails}
where we present a PoC protocol specialized to email communication.

\subsection{High-Level Overview}
\label{sec:high-level-overview}

\begin{figure}
  \centering
   \scalebox{.8}{
    \begin{tikzpicture}[minimum size=0.8cm]
      \node[businessman, align=center] (consent controller) at (0, 0) {\CC{} (\CCs{})};
      \node[alice, mirrored] (user) at (6, 0) {\UU{} (\UUs{})};
      \node[bob] (contractor) at (0, -3.5) {\PP{} (\PPs{})};
      \node[judge, mirrored, align=center] (judge) at (6, -3.5) {\JJ{} (\JJs{})};

      \node[police, mirrored, align=center] (authorization point) at (3, 0) {Authorization\\Point (\APs{})};

      \draw[<->] (authorization point) -- node[above, align=center] {Consent\\negotiation} (consent controller);
      \draw[<->] (user) -- node[above, align=center] {Consent\\decisions} (authorization point);
      \draw[->] ($ (authorization point.east) + (0.13, -0.28) $) -- node[below, inner sep=2pt, minimum size=0pt] {\color{midnight}\faEnvelope[regular]} ($ (user.west) + (-0.13, -0.28) $);

      \draw[->] (consent controller.base) ++ (-0.022, -0.1) -- node[left, align=center] {Delegation} (contractor);

      \draw[->] (contractor) -- node[below, sloped, align=center] {Send {\color{midnight}\faEnvelope[regular]}\,\VV{} (\VVs{})} ($ (authorization point.base) + (-0.3, -0.3) $);

      \draw[->] (authorization point.base) ++ (0.3, -0.3) -- node[below, sloped, align=center] {Report misuse} (judge);

    \end{tikzpicture}
  }
    \caption{Parties of a PoC protocol and interactions between
      them.
    }
  \label{fig:protocol}
\end{figure}
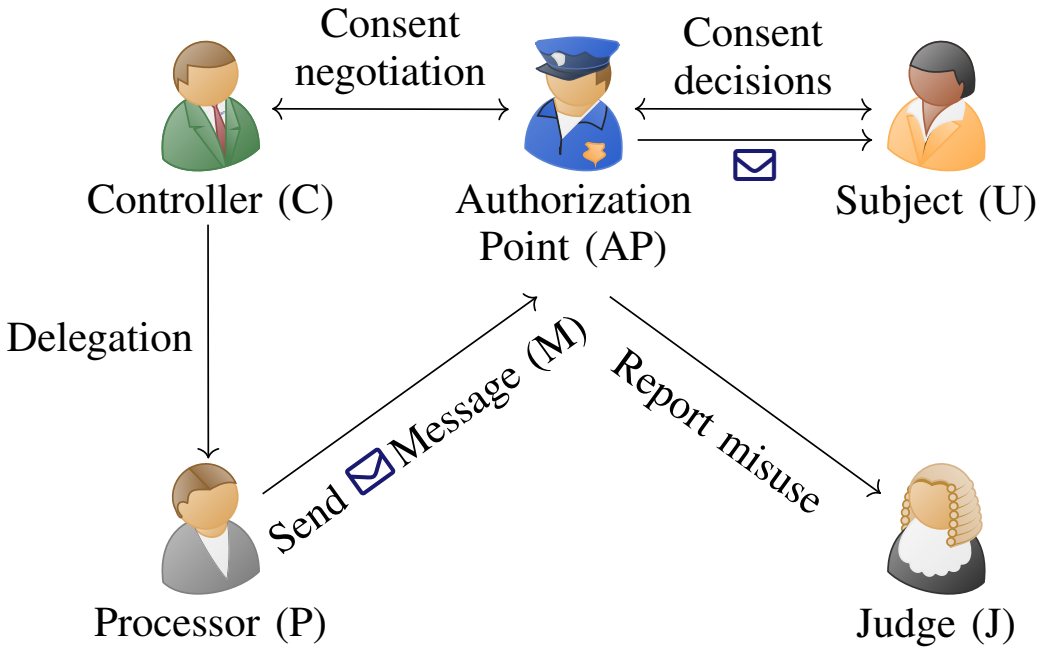

Figure~\ref{fig:protocol} shows the protocol parties and their
interactions. The \CC{} (\CCs{}) performs consent negotiation with a
\UU{} (\UUs{}) through the \UU{}'s \AP{} (\APs{}). \CCs{} can send
\UUs{} a consent request and receive back a consent token that
represents a cryptographic proof of consent. Alternatively, \UUs{} can
offer consent directly to \CCs{}. \UUs{} can also unilaterally
instruct its \APs{} to revoke consent granted to \CCs{}. To simplify
its use of the granted consent, \CCs{} can empower a \PP{} (\PPs{}) to
act on its behalf by performing consent delegation. The delegation
allows \PPs{} to send a \VV{} (\VVs{}), e.g., an email, with a
credential to \APs{} in \CCs{}'s name. Upon receipt of \VVs{} and the
credential, \APs{} decides whether to accept or reject \VVs{} after
validating the credential and ensuring that it refers to
\VVs{}. Successful validation implies that \UUs{} gave consent to
\CCs{} through \wf{request} or \wf{offer}. If \UUs{} decides that a
delivered \VVs{} is misusing consent, i.e., its contents do not match
the purpose claimed by \CCs{}, \UUs{} can instruct its \APs{} to
report \VVs{} to the \JJ{} (\JJs{}).

Note that the PoC specification does not forbid entities from having
multiple roles. In practice, entities may simultaneously run different
workflows in different roles. For example, an organization that has
its own email server and does not use a third-party email service to
send emails is both a \CC{} and a \PP{}. In the case of two
individuals sending \VV{}s to each other, the initiating individual
takes on the \CC{} role to ask the other individual for consent, while
in parallel it takes on the \UU{} role and grants consent to the other
individual. To support this, the individuals' \AP{}s act as \CC{}s on
their behalf. In this case, the individuals do not delegate consent
and instead use it directly.

\subsection{Protocol Description}
\label{sec:poc-protocol}

We now describe our PoC protocol implementing the
six workflows of Section~\ref{sec:problem-definition}.

\textbf{Keys and setup assumptions.}  We assume that all \CC{}s,
\PP{}s, and \UU{}s have an identifier ($\mathtt{\CCs{}\_id}$,
$\mathtt{\PPs{}\_id}$, $\mathtt{\UUs{}\_id}$) and own an asymmetric
key pair, $(sk_{\mathtt{\CCs{}}}, pk_{\mathtt{\CCs{}}})$,
$(sk_{\mathtt{\PPs{}}}, pk_{\mathtt{\PPs{}}})$, and
$(sk_{\mathtt{\UUs{}}}, pk_{\mathtt{\UUs{}}})$, respectively. \UU{}s'
key pairs are shared with, and managed by, their trusted
\AP{}s. \UU{}s, \CC{}s, and \PP{}s can exchange authentic public keys,
either through a first interaction over a secure (potentially
in-person) channel or by using a use-case-specific PKI. The PKI option
is also the way the \JJ{} obtains \CC{}s' and \PP{}s' authentic public
keys and is needed for the \wf{report} workflow to work. Entities that
take on multiple roles share the same key pair across those roles. We
write $\mathtt{sign}(sk, m)$ for a signature on $m$ created with the
secret key $sk$, which can be verified with the corresponding public
key. Quoted strings such as $\mathtt{\texttt{``}req\texttt{''}}$ are
tags that mark the type of a tuple. For each \CC{} that uses the
\wf{delegate} workflow to delegate consent, we assume that the \CC{}
shares a secure (confidential and authenticated) channel with the
\PP{} and that the \CC{} has an out-of-band way to distribute
revocation notifications for delegation certificates. Alternatively,
short-lived delegation certificates can be used. The consent
negotiation between a \CC{} and a \UU{} does not require out-of-band
revocation notifications since revocation occurs in-channel, as we
will explain shortly.
\begin{figure}[t]
  \centering
  \footnotesize
  \setlength{\tabcolsep}{2pt}
  \renewcommand{\arraystretch}{1.05}
  \settowidth{\wfpartywidth}{\APs{}}
  \begin{tabularx}{\linewidth}{@{}l@{\hspace{0.6em}}wl{\wfpartywidth}@{\hspace{0.3em}}c@{\hspace{0.3em}}wl{\wfpartywidth}@{\hspace{0.5em}}>{\raggedright\arraybackslash}X@{}}
    \toprule
    \wf{delegate} & \CCs{} & & & Generate $\mathtt{cert}^{\mathtt{\CCs{}}}_{\mathtt{\PPs{}}}$ for \PPs{}'s public key $pk_{\mathtt{\PPs{}}}$ \\ 
                  & \CCs{} & $\rightarrow$ & \PPs{} & $\mathtt{cert}^{\mathtt{\CCs{}}}_{\mathtt{\PPs{}}}$ \\
                  & \PPs{} & & & Store certificate \\
    \midrule
    \wf{request}  & \CCs{} & $\rightarrow$ & \APs{} & $\mathtt{consent\_req}$, $\sigma_{\mathtt{\CCs{}}}$ \\
                  & \APs{} & $\rightarrow$ & \UUs{} & Grant consent? \\
                  & \UUs{} & $\rightarrow$ & \APs{} & Yes \\
                  & \APs{} & $\rightarrow$ & \CCs{} & $\mathtt{consent\_token}$ \\
    \midrule
    \wf{offer}    & \UUs{} & $\rightarrow$ & \APs{} & Give consent for purpose $\mathtt{purpose}$ to \CCs{} \\
                  & \APs{} & $\rightarrow$ & \CCs{} & $\mathtt{consent\_offer}$, $\sigma_{\mathtt{\UUs{}}}$ \\
                  & \CCs{} & & & Append $\sigma_{\mathtt{\CCs{}}}$ to $\mathtt{consent\_offer}$; store result as $\mathtt{consent\_token}$ \\
    \midrule
    \wf{send}     & \CCs{} & $\rightarrow$ & \PPs{} & \VVs{}, $\mathtt{consent\_token}$ \\
                  & \PPs{} & $\rightarrow$ & \APs{} & $\mathtt{credential}$, \VVs{} \\
                  & \APs{} & & & Verify $\mathtt{credential}$ $\land$ authenticate \VVs{} $\land$ accept (deliver) or reject (discard) \VVs{} \\
                  & \APs{} & $\rightarrow$ & \UUs{} & \VVs{} \\
    \midrule
    \wf{revoke}   & \UUs{} & $\rightarrow$ & \APs{} & Revoke consent for \CCs{} \\
                  & \APs{} & $\rightarrow$ & \CCs{} & $\mathtt{revocation\_msg}$, $\sigma_{\mathtt{rev}}$ \\
    \midrule
    \wf{report}   & \UUs{} & $\rightarrow$ & \APs{} & Report \CCs{} for misusing consent \\
                  & \APs{} & $\rightarrow$ & \JJs{} & $\mathtt{report\_msg}$ \\
    \bottomrule
  \end{tabularx}
  \caption{The six workflows of the PoC protocol.}
  \label{fig:workflows}
\end{figure}

\textbf{Consent delegation (\wf{delegate}).} As shown in
Figure~\ref{fig:workflows}, to delegate consent to a specific \PP{}
\PPs{}, the \CC{} \CCs{} retrieves \PPs{}'s authentic public key
$pk_{\mathtt{\PPs{}}}$ and issues \PPs{} a standard public-key
certificate, $\mathtt{cert}_{\mathtt{\PPs{}}}^{\mathtt{\CCs{}}}$.

\textbf{Consent request (\wf{request}).}  To request consent, \CCs{}
first sends \APs{} a tuple $\mathtt{consent\_req}$ together with its
signature
$\sigma_{\mathtt{\CCs{}}} = \mathtt{sign}(sk_{\mathtt{\CCs{}}},
\mathtt{consent\_req})$. The tuple is
$\mathtt{consent\_req} =\langle \mathtt{\texttt{``}req\texttt{''},
  \CCs{}\_id, \UUs{}\_id, serial, purpose}\rangle$, where
$\mathtt{\CCs{}\_id}$ is a human-readable
identifier for \CCs{} (e.g., a DNS name) used to retrieve \CCs{}'s
authentic public key, $\mathtt{\UUs{}\_id}$ is the corresponding
identifier for \UUs{}, $\mathtt{serial}$ is a nonce that \APs{}
accepts only once, and $\mathtt{purpose}$ is a human-readable string that
describes the purpose under which \CCs{} can send \VV{}s to \UUs{}.
Common examples include ``marketing'' or ``order status.''  Next,
\APs{} verifies \CCs{}'s signature and asks \UUs{} to decide whether
to accept or reject the consent request. If \UUs{} accepts, \APs{}
answers with a $\mathtt{consent\_token}$, a tuple with the following
data:
\begin{align*}
  &\mathtt{consent\_token} = \langle \mathtt{\texttt{``}token\texttt{''}, consent\_req,}\ \sigma_{\mathtt{\CCs{}}},\ \sigma_{\mathtt{\UUs{}}}\rangle\\
  &\sigma_{\mathtt{\UUs{}}} = \mathtt{sign}(sk_{\mathtt{\UUs{}}}, \langle \mathtt{\texttt{``}token\texttt{''}, consent\_req} \rangle).
\end{align*}
To create $\mathtt{consent\_token}$, \APs{} signs the tag and
$\mathtt{consent\_req}$ with \UUs{}'s secret key
$sk_{\mathtt{\UUs{}}}$ and combines the signature with
$\mathtt{consent\_req}$ and \CCs{}'s signature. \CCs{} stores the received
$\mathtt{consent\_token}$ for later use in the \wf{send}
workflow.

\textbf{Consent offer (\wf{offer}).} In this workflow, \UUs{} first informs its \APs{} that it
wishes to offer consent to \CCs{} for the purpose
$\mathtt{purpose}$. \APs{} then sends to \CCs{} a tuple
$\mathtt{consent\_offer}$ with its signature $\sigma_{\mathtt{\UUs{}}} = \mathtt{sign}(sk_{\mathtt{\UUs{}}}, \mathtt{consent\_offer})$, where
$\mathtt{consent\_offer} = \langle \mathtt{\texttt{``}offer\texttt{''}, \CCs{}\_id, \UUs{}\_id, serial, purpose}\rangle$.
The fields have the same meaning as the fields from the
$\mathtt{consent\_req}$ tuple, except that \CCs{}
accepts each $\mathtt{serial}$ only once. Upon receipt of $\mathtt{consent\_offer}$,
\CCs{} appends to it its signature
$\sigma_{\mathtt{\CCs{}}} = \mathtt{sign}(sk_{\mathtt{\CCs{}}},
\langle \mathtt{\texttt{``}token\texttt{''}, consent\_offer} \rangle)$ and stores the
resulting tuple as $\mathtt{consent\_token}$.

\textbf{Sending a \VV{} (\wf{send}).} To use a consent token to send
\VV{}s, \CCs{} first sends to \PPs{}, over their secure channel, a
\VV{} \VVs{} and the corresponding consent token, thereby instructing
\PPs{} to send \VVs{}. \PPs{} then
binds the token to \VVs{} by creating a $\mathtt{credential}$ tuple
and then sends both $\mathtt{credential}$ and \VVs{} to \UUs{}'s
\APs{} for verification. The $\mathtt{credential}$ tuple contains the
following data:
\begin{align*}
  &\mathtt{credential} = \langle \mathtt{\texttt{``}cred\texttt{''}, content,}\ \sigma_{\mathtt{\PPs{}}}\rangle\\
  &\mathtt{content} = \langle\mathtt{\VVs{}\_id, purpose, consent\_token,}\ \mathtt{cert}_{\mathtt{\PPs{}}}^{\mathtt{\CCs{}}}\rangle\\
  &\sigma_{\mathtt{\PPs{}}} = \mathtt{sign}(sk_{\mathtt{\PPs{}}}, \langle \mathtt{\texttt{``}cred\texttt{''}, content} \rangle).
\end{align*}
Here $\mathtt{\VVs{}\_id}$ is the hash of \VVs{}. $\mathtt{purpose}$
represents the reason \PPs{} (and therefore also \CCs{}) uses to
justify sending \VVs{} to \UUs{}. $\mathtt{consent\_token}$ is the
token that \CCs{} stored at the end of the \wf{request} or \wf{offer}
workflow. $\mathtt{cert}_{\mathtt{\PPs{}}}^{\mathtt{\CCs{}}}$ is the
delegation certificate \CCs{} issued to \PPs{} in
\wf{delegate}. Finally, $\sigma_{\mathtt{\PPs{}}}$ is \PPs{}'s
signature over $\mathtt{content}$, created with \PPs{}'s secret key
$sk_{\mathtt{\PPs{}}}$. In case \CCs{} does not use delegation and
sends \VV{}s itself,
$\mathtt{cert}_{\mathtt{\PPs{}}}^{\mathtt{\CCs{}}}$ is set to
$\mathtt{null}$ and $\sigma_{\mathtt{\PPs{}}}$ is created using
\CCs{}'s secret key $sk_{\mathtt{\CCs{}}}$ directly and \APs{} skips
the certificate checks.

To verify $\mathtt{credential}$, \APs{} first retrieves \CCs{}'s and
\PPs{}'s public keys. \APs{} then checks that: the hash of \VVs{}
matches $\mathtt{\VVs{}\_id}$, that $\sigma_{\mathtt{\CCs{}}}$ and
$\sigma_{\mathtt{\UUs{}}}$ in $\mathtt{consent\_token}$ are valid,
that the token names \UUs{} and the claimed $\mathtt{purpose}$, that
\UUs{}'s consent to \CCs{} for $\mathtt{purpose}$ is not revoked, that
$\mathtt{cert}_{\mathtt{\PPs{}}}^{\mathtt{\CCs{}}}$ is valid,
certifies $pk_{\mathtt{\PPs{}}}$, and is not revoked, and that
$\sigma_{\mathtt{\PPs{}}}$ is valid. Finally, \APs{} accepts \VVs{}
and delivers it to \UUs{} if all checks pass, and discards it
otherwise.

The $\mathtt{credential}$ also ensures accountability. When \VVs{} is
reported by \UUs{} for purpose misuse, \JJs{} must decide who is
responsible for it. If \CCs{} signed the credential itself, \JJs{}
concludes that \CCs{} is corrupt. If \PPs{} certified by \CCs{} signed
it, \JJs{} concludes that \CCs{} or \PPs{} is corrupt. Which of the
two answers for the misuse must then be resolved in court.

\textbf{Revocation (\wf{revoke}).} To issue consent revocation
notifications, the protocol does not use a trusted third-party
revocation server. Instead, as shown in Figure~\ref{fig:workflows},
whenever \UUs{} wishes to revoke consent given to \CCs{}, \UUs{}'s
\APs{} sends a tuple $\mathtt{revocation\_msg}$ together with a
signature
$\sigma_{\mathtt{rev}} = \mathtt{sign}(sk_{\mathtt{\UUs{}}},
\mathtt{revocation\_msg})$, where
$\mathtt{revocation\_msg} = \langle \mathtt{\texttt{``}rev\texttt{''}, \CCs{}\_id, \UUs{}\_id, serial, purpose}\rangle$.

The notification is sent over the same communication channel \PPs{}
uses to send \VV{}s to \UUs{}, or alternatively to a dedicated
revocation endpoint optionally established during consent negotiation
(not pictured for simplicity). The revocation takes effect immediately
at the \APs{}, independently of whether the notification arrives. In
case a revocation notification is lost or dropped and \PPs{} attempts
to send \VVs{} to \UUs{}, \APs{} responds with a ``missing consent''
message signed with \UUs{}'s secret key $sk_{\mathtt{\UUs{}}}$. This
approach is analogous to OAuth, where a client learns of a revoked
token~\cite{rfc7009} from the error response to its next
request~\cite[Sec.~5.2]{OAuth}.

\textbf{Reporting misuse (\wf{report}).} Finally, in case \UUs{}
suspects that an \VVs{} it received from \CCs{} is misusing consent,
\UUs{} can instruct \APs{} to report \CCs{} to \JJs{} as shown in
Figure~\ref{fig:workflows}. \APs{} then sends to \JJs{} a tuple
$\mathtt{report\_msg} = \langle \text{\VVs{}},
\mathtt{credential}\rangle$, where \VVs{} is the \VV{} \UUs{} reports
and $\mathtt{credential}$ is the tuple \PPs{} sent alongside it in the
\wf{send} workflow. \JJs{} then verifies all signatures to determine
\VVs{}'s authenticity and compares \VVs{}'s claimed purpose with its
contents to determine whether consent was misused by sending \VVs{}
and, if so, who is responsible, as described above. Note that an
additional signature from \UUs{} is not required since the
$\mathtt{credential}$ tuple has all the necessary information. We do
not consider an \VVs{} sent after revocation, and with a previously
consented-to purpose, to be reportable since \UUs{}'s \APs{} will
simply discard \VVs{}, so it never reaches \UUs{}.

\subsection{Security Analysis}
\label{sec:security-analysis}

We first give a brief introduction to the Tamarin prover~\cite{basin2025modeling}, and then describe
our modeling of the protocol properties from
Table~\ref{tab:overview-table} using first-order logic formulas.

\subsubsection{Introduction to Tamarin}
\label{sec:intro-tamarin}

The Tamarin prover~\cite{basin2025modeling} is a protocol verification
tool that supports modeling and analysis of communication protocols in
a symbolic model with an unbounded number of protocol role
instances. It has been used to verify the security of well-known
protocols such as TLS 1.3~\cite{tamarin-TLS},
EMV~\cite{basinEMVStandardBreak2021}, and 5G~\cite{tamarin-5G}.

A protocol model consists primarily of a set of multiset rewrite rules
that describe how protocol roles behave and a set of \emph{lemmata},
which are first-order logic formulas specifying properties. Multiset
rewrite rules have the form $L \xrightarrow{\mathit{ActionFacts}} R$
where $L$, $\mathit{ActionFacts}$, and $R$ are multisets of facts
and the rule describes how a state containing $L$ is transformed into
one containing $R$. Tamarin comes with a built-in
adversary model defined by an extendable set of multiset rewrite
rules.


To verify if a property holds, Tamarin performs a backwards search
starting from a negated lemma to try and find an execution trace that
satisfies it. If it cannot find such a trace, that is, all possible
executions result in a contradiction or no rewrite rule is applicable,
Tamarin concludes that the original lemma holds. Alternatively,
Tamarin can also search for at least one trace that satisfies a lemma,
a feature we use to show that our model can execute all six
workflows. To automate this process, Tamarin comes with heuristics
that steer the search towards likely contradictions.
Note that
heuristics only change the order in which the proof space is explored
and they do not affect the soundness of verification.

\subsubsection{Tamarin Model}
\label{sec:tamarin-model}

For the general PoC protocol, we model four roles as protocol
participants: \UU{}, \AP{}, \CC{}, and \PP{}. We provision every
\UU{}, \CC{}, and \PP{} with an asymmetric key pair and model all six
PoC workflows as described in Section~\ref{sec:poc-protocol}. Due to
Tamarin's limitations, the \JJ{} is not a participant with its own
rewrite rules. We model the \JJ{}'s logic implicitly as an action fact
on all relevant rules where unwanted behavior occurs.

We allow the adversary to corrupt a \UU{}, \CC{} or \PP{} at any
time. Whenever this happens, we output a $\mathtt{Corrupted(X)}$
action fact where $\mathtt{X}$ is the entity corrupted. Through
corruption, the adversary gains access to the entity's secure channels
and secret key, allowing it to forge messages in the entity's name. We
additionally assume that a secure channel is available between the
\AP{} and the \UU{} for expressing consent preferences and for
delivering \VV{}s, and that public keys are stored in an append-only
log that authenticates whoever registers a key. In practice, this
could be done by using a Key Transparency
Architecture~\cite{keytrans-architecture-draft}.

\subsubsection{Formal Security Properties}
\label{sec:form-secur-prop}

We formalize the four
requirements \textbf{CP}, \textbf{DG}, \textbf{CD}, and \textbf{CA},
as Tamarin lemmata
$\mathtt{consent\_purpose}$, $\mathtt{delivery\_guarantee}$,
$\mathtt{consent\_demonstration}$, and $\mathtt{consent\_authenticity}$,
respectively. We formalize the existence requirements
\textbf{EX}$_W$ as the lemmata
$\mathtt{exists\_}\{\mathtt{delegate},\mathtt{request},\mathtt{offer},...\}$.
We prove these lemmata but do not discuss them here due to their triviality.

In general, a lemma starts with a quantifier, ``$\mathtt{All}$'' or
``$\mathtt{Ex}$'' (i.e., $\forall$ or $\exists$), followed by a list
of variables and a dot. $\mathtt{U}$ denotes the \UU{}, $\mathtt{C}$
the \CC{}, $\mathtt{P}$ the \PP{}, and $\mathtt{M}$ the
\VV{}. Variables prefixed with ``\texttt{\#}'' are time-points
that can be compared for equality $=$ or order $<$. The rest of the
lemma consists of logical statements over nested quantifiers and
action facts of the form ``$\mathtt{Fact(a, b, c) @i}$'', where
$\mathtt{Fact}$ is the action fact name, the parentheses contain a
list of terms (here $\mathtt{a}$, $\mathtt{b}$, and $\mathtt{c}$), and
the variable prefixed with $\mathtt{@}$ is the time-point when the
action fact is output. All action facts of one rewrite rule application share its
time-point and no two rule applications happen at the same time. The
full Tamarin model with all lemmata, restrictions, and proofs is
available in our repository
(see Section~\ref{sec:introduction}).

\begin{lstlisting}[caption={Tamarin lemmata for \textbf{CP}, \textbf{DG}, \textbf{CD}, and \textbf{CA}.}, label={lst:lemmas}, escapeinside={(*@}{@*)}]
lemma consent_purpose: "All U C M purpose #i.
   AcceptConsent(U, C, M, purpose) @i
  ==> Ex #k. GiveConsent(U, C, purpose) @k & #k < #i &
    not (Ex #l. RevokeConsent(U, C, purpose) @l &
          #k < #l & #l < #i)"

lemma delivery_guarantee: "All U C M purpose #i.
   (ConsentDecision(U, C, M, purpose) @i &
    Ex #j. GiveConsent(U, C, purpose) @j & #j < #i &
     not (Ex #k. RevokeConsent(U, C, purpose) @k &
           #j < #k & #k < #i))
  ==> AcceptConsent(U, C, M, purpose) @i"

lemma consent_demonstration: "All C U M purpose #i.
   UseConsent(C, U, M, purpose) @i
  ==> Ex ev. JudgeChecksEvidence(C, U, M, purpose,
                                 ev, true) @i"

lemma consent_authenticity:
  "All report C P actual_purpose purpose #i.
   JudgeChecksReport(report, C, P, true,
                     actual_purpose, purpose) @i &
   not (actual_purpose = purpose)
  ==> (Ex #c. Corrupted(C) @c & #c < #i) |
      (Ex #d #c. DelegateConsent(C, P) @d &
        #d < #i & Corrupted(P) @c & #c < #i)"
\end{lstlisting}

\textbf{\texttt{consent\_purpose} (CP).}  Listing~\ref{lst:lemmas}
shows all four lemmata. The $\mathtt{AcceptConsent}$ action fact is
output whenever $\mathtt{U}$'s \AP{} accepts a \VV{} from $\mathtt{C}$
that invokes $\mathtt{purpose}$. We prove that if $\mathtt{U}$'s \AP{}
accepts a \VV{} $\mathtt{M}$ in $\mathtt{U}$'s name, then $\mathtt{U}$
must have consented to receive \VV{}s from $\mathtt{C}$ for the
$\mathtt{purpose}$ the \VV{} is invoking and $\mathtt{U}$ did not
revoke the consent in the meantime.

\textbf{\texttt{delivery\_guarantee} (DG).}  A
$\mathtt{ConsentDecision}$ action fact is output whenever
$\mathtt{U}$'s \AP{} must decide to accept or reject a \VV{} from
$\mathtt{C}$ that invokes $\mathtt{purpose}$, which it does only after
verifying the \VV{}'s credential. If $\mathtt{U}$ consented to receive
\VV{}s from $\mathtt{C}$ for $\mathtt{purpose}$ before the decision,
and the consent was not revoked in the meantime, then $\mathtt{U}$'s
\AP{} will always accept the \VV{}.

\textbf{\texttt{consent\_demonstration} (CD).} A $\mathtt{UseConsent}$
action fact is output whenever an honest $\mathtt{C}$ uses $\mathtt{U}$'s
consent to send \VV{} $\mathtt{M}$, either directly or by instructing
a \PP{}. In the same step, $\mathtt{C}$ keeps evidence $\mathtt{ev}$
necessary to prove to a \JJ{} that it received consent from
$\mathtt{U}$ for $\mathtt{M}$. The $\mathtt{JudgeChecksEvidence}$
action fact records the \JJ{}'s examination of $\mathtt{ev}$ and the
last term records the judgement, in our case $\mathtt{true}$.

\textbf{\texttt{consent\_authenticity} (CA).} Whenever $\mathtt{U}$
reports a \VV{} for misuse, we output the $\mathtt{JudgeChecksReport}$
action fact. It records the \JJ{}'s examination of $\mathtt{report}$,
which contains the reported \VV{} and its credential. $\mathtt{C}$ is
the \CC{} named in the credential, $\mathtt{P}$ is the party that
signed the credential, $\mathtt{true}$ is the result of the \JJ{}'s
signature checks, $\mathtt{actual\_purpose}$ is the purpose the
\VV{}'s content is about, and $\mathtt{purpose}$ is the purpose
claimed in the credential. If all checks succeed and the two purposes
differ, the \JJ{} concludes that $\mathtt{C}$ or its delegate
$\mathtt{P}$ ($\mathtt{DelegateConsent}$) is corrupted.

\subsubsection{Formal Verification}
The model contains around 1500 lines of code and takes around 2
minutes to verify automatically with Tamarin~1.13.0 on a server with
two 12-core Intel Xeon E5-2650 v4 CPUs and 256 GB of RAM.

\section{Proof of Consent (PoC) for Email}
\label{sec:poc-emails}

We present next a PoC protocol for email that satisfies the PoC
security properties while reusing existing email infrastructure. This
makes the protocol backwards-compatible with existing email servers
and clients, and simplifies deployment for organizations. We separate the protocol into two layers: 1) a
\emph{consent store} layer that records granted and received consent
and supports two different backends, and 2) a \emph{message layer}
that uses custom email headers and relies on the consent store to
decide on emails. One consent store backend uses vCards synced over
CardDAV and the other OAuth with Rich Authorization Requests (RAR).

\textbf{Assumptions.} For our PoC for email protocol, we assume that
DNS is uncompromised and that email authentication, more specifically
DKIM~\cite{rfc6376}, is correctly configured. We use DNS domains and
email addresses under these domains as \CC{}, \PP{}, and \UU{}
identifiers, DKIM DNS records for consent delegation, and DKIM as a
substitute for signatures whenever possible. Email providers take on
the role of \AP{}s and \PP{}s, while the new consent store layer
replaces the consent tokens from the general PoC protocol.

\subsection{Consent Store}
\label{sec:email-overview}

Both \UU{}s' \AP{}s and \CC{}s keep a mapping from addresses and
domains to two sets: a granted-consent set and a received-consent set.
These sets are modified by PoC workflows and out-of-band interactions
between parties (e.g., an in-person meeting to exchange consent) and
can be seen as a specific type of allowlists. To enable these
modifications, a consent store must support adding consent, removing
consent, and consent lookup, given a sending party's address or
domain. In the following, we present two possible backends.
Table~\ref{tab:email-backends} summarizes how PoC workflows are
realized with either backend.

\textbf{vCard/CardDAV backend.} For end users, we use an address book
to record granted and received consent. The purposes are stored as
custom properties of the contacts and are negotiated in-band using
custom email headers of the message layer
(Section~\ref{sec:email-headers}). Each contact can either represent a
single person's email or a domain. An advantage of vCards is that many
email providers also provide automatic syncing of address books to
multiple devices. This gives us a distributed database that tracks
granted and received consent.

While organizations can also use address books, we expect them to
store granted and received consent in a local or distributed
database. Since this is an implementation detail, for simplicity, in
the rest of the paper we do not differentiate between storage methods
for end users and organizations, and instead use the term ``vCard
backend'' interchangeably for both.

\textbf{OAuth backend.} OAuth is a widely used and standardized
authorization framework that enables third-party entities to access
resources on behalf of a resource owner or on their own
behalf~\cite{OAuth}. We can use OAuth as a consent store by encoding
``consent to receive a message for purpose X from participant Y'' as a
resource a \UU{} can grant access to. The OAuth resource owner and
OAuth client correspond respectively to the \UU{} and the \CC{}, while
the OAuth resource server and authorization server together implement
the functionality of the \AP{}.

We use OAuth Rich Authorization Requests (RAR)~\cite{OAuth-RAR} to
embed the purpose and \CC{}'s identity into OAuth authorization
requests, which show the resource owner the purpose of a request and
the entity making it. Upon receiving a \VV{}, the receiving \UU{}'s
\AP{} can query the authorization server to decide whether the \VV{}
should be accepted. This lookup is a consent-store query for the
grants between a sender and a recipient; it is not token
introspection~\cite{rfc7662}, which only reports whether a presented
token is active.

In order for a \CC{} and \UU{} to use OAuth as a backend, the \CC{}
must be registered as an OAuth client of the \UU{}'s OAuth
server. While this can be done on the fly with Dynamic Client
Registration~\cite{OAuth-DCR}, in practice, we expect the OAuth
backend to be mostly offered by, and used between, large email
providers since they already have all of the necessary infrastructure
and can profit from the simple implementation of PoC with OAuth.

\begin{table}[t]
  \centering
  \footnotesize
  \setlength{\tabcolsep}{3pt}
  \renewcommand{\arraystretch}{1.1}
  \caption{Realization of the PoC workflows with the two consent-store backends.}
  \label{tab:email-backends}
  \begin{tabularx}{\linewidth}{@{}l>{\raggedright\arraybackslash}X>{\raggedright\arraybackslash}X@{}}
    \toprule
    \textbf{Workflow} & \textbf{vCard/CardDAV} & \textbf{OAuth} \\
    \midrule
    \wf{delegate} & DNS delegation with DKIM & OAuth Token Exchange \\
    \wf{request}  & Request header & Request header and OAuth Authorization Code grant \\
    \wf{offer}    & Grant header & OAuth Authorization Code grant \\
    \wf{send}     & Use-purpose header & Use-purpose header \\
    \wf{revoke}   & Revocation header & Withdrawal at the OAuth server \\
    \wf{report}   & \multicolumn{2}{c}{Forward DKIM-signed email to a \JJ{}} \\
    \bottomrule
  \end{tabularx}
\end{table}

\subsection{Message Layer}
\label{sec:email-headers}

For emails to work as \VV{}s, every email sent by a PoC participant
must include one or more PoC email headers with the following
semantics, where a purpose is a human-readable string such as
``newsletter'':

\noindent $\bullet$ \emph{Request header:} Asks the recipient for
consent to send them emails for a specific purpose.

\noindent $\bullet$ \emph{Grant header:} Gives the recipient consent to
send emails for a specific purpose.

\noindent $\bullet$ \emph{Use-purpose header:} States the purpose of
the email.

\noindent $\bullet$ \emph{Revocation header:} Informs the recipient
that it is no longer allowed to send email for a specific purpose.

\noindent $\bullet$ \emph{Backend header:} Lists consent-store
backends. When sent alongside a request header, it lists the backends
the sender supports. When sent alongside a use-purpose header, it
names the backend the claimed purpose rests on. In this function, the
header serves only as a hint for the recipient as to which consent
store backend to query.

By adding the PoC headers into the DKIM signature and by ensuring that
the email \texttt{From:} field is aligned with the signing domain
(the \texttt{d=} tag of the DKIM header) by using
DMARC~\cite{rfc9989}, we ensure sender
authenticity in all of our PoC workflows. With this, we can check the
sender against the consent store to ensure the email is only accepted
with the appropriate consent.

\subsection{Consent Workflows}
\label{sec:email-workflows}

We now present the six consent workflows from
Section~\ref{sec:problem-definition} for email. We first explain how
they work with the vCard backend (i) and then with the OAuth backend
(ii).

\textbf{Consent delegation (\wf{delegate}).} (i) Given the signing
domain \texttt{d} and the key selector \texttt{s} of a DKIM record
(its \texttt{d=} and \texttt{s=} tags), a \CC{} delegates
consent to a \PP{} by creating a CNAME record at
\texttt{s.\_domainkey.d} pointing at a TXT entry under the \PP{}'s
control. This allows the \PP{} to send emails in the \CC{}'s
name. (ii) To delegate consent, the \CC{} requests an actor token from
the \PP{}, for example, a JWT signed by the \PP{}, and sends it to the
\AP{} in a token exchange request~\cite{OAuth-token-exchange}. The
\CC{} receives back a token that we use as proof that the \AP{}
approved the delegation.

\textbf{Consent request (\wf{request}).} For both (i) and (ii), when
the \CC{} sends an email to the \UU{}'s \AP{} with a request header,
the \AP{} first runs the email through a traditional spam filter
(outside our analysis) and delivers it to the \UU{} if it is not
classified as spam. For (i), if the \UU{} accepts the purpose
requested in the header, the \AP{} sends back an email with the grant
header set to the requested purpose and both the \CC{} and the \AP{}
record the granted purpose. In (ii), the initial request email
additionally includes a link to a \PP{}-controlled URI that initiates
an OAuth Authorization Code grant. If the \UU{} decides to accept the
requested purpose, the \UU{}'s device shows a standard OAuth
accept/reject dialog that authorizes the \CC{} to send email for the
requested purpose.


\textbf{Consent offer (\wf{offer}).} (i) The \UU{}'s \AP{} sends an
email to the \CC{} with the grant header set to the purpose for which
the \UU{} wishes to grant the \CC{} the permission to send the \UU{}
emails. Both the \CC{} and the \AP{} record the granted purpose. (ii)
We assume that the \CC{} has a canonical URL for initiating OAuth
Authorization Code grants. The \UU{}'s \AP{} can then initiate an
OAuth Authorization Code grant with the \UU{}'s chosen purpose as in
the \wf{request} workflow.

\textbf{Sending a \VV{} (\wf{send}).} For both (i) and (ii), the
\CC{}'s \PP{} sends an email with a use-purpose header set to the
\CC{}'s desired purpose and a backend header naming vCard for (i) and
OAuth for (ii). Upon receiving a \VV{} with the use-purpose header
set, the \AP{} queries the appropriate consent store backend for the
sender's domain and email address. If it returns a hit, the purpose
claimed by the sender is compared to the purposes returned by the
query and, if there is a match, the email is accepted. Otherwise, the
email is rejected and a special ``insufficient-permissions'' email is
sent back. Upon receiving it, the \CC{} removes the grant from its
consent store. A \CC{} that sends messages through a third-party \PP{}
instructs the \PP{} for each email over a secure channel, as in the
general protocol.


\textbf{Revocation (\wf{revoke}).} If a \UU{} decides to revoke
consent for purpose $P$ from a \CC{}, the \AP{} removes the purpose
$P$ from the consent store and, for (i), sends an email to the \CC{}
with a revocation header set to $P$. Upon receiving a revocation
email, the \CC{} removes the grant from its consent store. For (ii),
the \AP{} revokes the corresponding OAuth grant.

\textbf{Reporting misuse (\wf{report}).} When a \UU{} reports an email
for consent abuse, the \AP{} forwards the email to the \JJ{}. In (ii),
the \AP{} additionally hands over the key under which it authenticated
the email and, if a \PP{} sent the email, the \CC{}'s signed token
exchange request and the token issued in response. The \JJ{} then
performs standard email authentication to verify that the email was
sent by the \CC{} or by a \PP{} in the \CC{}'s name. If the
authentication succeeds and the purpose of the email's content does
not match the purpose in the use-purpose header, the \JJ{} concludes
that the \CC{} or the \PP{} that signed the email is corrupt.

\subsection{Security Analysis}
\label{sec:email-security}
We again use Tamarin to model the PoC for email protocol. We model two
main roles: individuals and organizations, where an organization can
act as the email provider and server of its domains. We model the two
consent store backends as two variants of the model: a local store
(i), where each party records the consent it gave and received, and an
OAuth store (ii), where the \UU{}'s email provider records the \UU{}'s
consent and senders hold tokens signed by that provider. We allow
organizations to have private employee-only domains, offer public
email services, or delegate their email handling to other
organizations.

In addition to our six PoC workflows, we also model common use cases
covering the communication examples in
Table~\ref{tab:interaction-types}: an online newsletter subscription
flow, an in-person medical appointment, two people exchanging their
contacts in person, a person sending a job application, and two
organizations exchanging invoices.

\textbf{Double opt-in leaves no verifiable evidence.} While modeling
the newsletter subscription flow, we identified an accountability
issue with the commonly used double opt-in flow where an organization
sends an email with a confirmation URL that a user must click to
receive the newsletter. A malicious organization can send a double
opt-in URL to any user, record a fake ``click'', and then send
newsletters to users without their consent and without leaving
evidence for the user to report them to a judge. PoC prevents this
issue by replacing the URL with a consent grant email that a user's
email provider sends to the organization. This shows that PoC goes
beyond the current best practices for organizations wishing to collect
consent from their users.

\textbf{Security properties.} We prove that the PoC for email protocol
satisfies the same security properties from
Section~\ref{sec:form-secur-prop} that the general PoC model
satisfies, up to technical differences due to our model describing
concrete organizations and individuals. We prove this for both the
local and the OAuth consent store. In addition to the
assumptions stated at the beginning of this section, we assume that
the \UU{}'s email service is honest and that the parties' public keys
are stored in an append-only log, for example, using a Key
Transparency Architecture~\cite{keytrans-architecture-draft}.

\textbf{Formal verification.} Our model contains around 4400 lines of
code for both consent store types. It takes around 7 minutes to
verify with the local consent store and around 24 minutes with the
OAuth consent store on our server.

\section{Implementation and Evaluation}
\label{sec:evaluation}
In this section, we present our implementation of the PoC for email
protocol and its performance evaluation. We implement the
\wf{request}, \wf{offer}, \wf{send}, and \wf{revoke} workflows from
Section~\ref{sec:poc-emails} for both backends. For \wf{delegate}, we
only implement DNS delegation and use it for both backends. We do not
implement \wf{report}, since it only makes sense with a real \JJ{}. We
demonstrate two use cases: the newsletter use case and user-to-user
email communication. These two use cases cover the most important
user-visible functionalities of our protocol. Use cases that involve
in-person contact perform the same steps as our online examples; we
leave those as an engineering exercise.

\subsection{Implementation}
Our PoC for email implementation consists of three components totaling
around 4800 lines of code: 1) a web server that acts as a \CC{} and
offers a subscription service that works with both the vCard and the
OAuth backend (the \emph{newsletter server}), 2) an OAuth
authorization server that works as a consent store (the \emph{OAuth
  consent server}), of which every email provider runs one for its
users, and 3) a Thunderbird email client extension that acts as the
\UU{}'s \AP{} on chosen email accounts for both types of backend. We
develop the servers in TypeScript and the extension in JavaScript, and
use Docker Compose to deploy all components on a single machine. To
allow our components to send and receive emails, we deploy one Maddy
mail server per email provider, which signs outgoing emails with DKIM
and verifies the DKIM signatures of incoming ones, and a sending
service that plays the role of the \PP{}: the newsletter server
delegates to it with a DKIM CNAME record
(Section~\ref{sec:email-workflows}). We use SQLite databases to keep
track of subscribers on the newsletter server and to store grants on
the OAuth consent server. We use address books to keep track of issued
or received grants in the Thunderbird extension. Besides the PoC
headers from Section~\ref{sec:poc-emails}, our implementation uses a
few implementation-specific headers, whose size we include in our
measurements.

The Thunderbird extension filters all incoming emails into various
email directories depending on their headers and the consent store's
state. Incoming emails that do not support PoC or that claim a purpose
for which their sender has no consent are filed into an ``Untrusted''
directory. Incoming emails that request a purpose are filed into an
``Introductory'' directory. Emails that claim a purpose and whose
senders have the corresponding purpose in the consent store are filed
into a ``Trusted'' directory. Emails whose sender's consent was
revoked or whose PoC headers are malformed are filed into a
``Discarded'' directory. In practice, such emails would be simply
deleted. We provide more information about the implementation and how
to test it in our repository
(see Section~\ref{sec:introduction}).

\subsubsection{Automated Purpose Discrepancy Detection}
\label{sec:ml-detection}

The addition of the claimed purpose in the email header may allow
existing content-based email filters to perform an easier
classification task than is currently possible. To illustrate how this
could work, we added an automated purpose discrepancy detection step
to our prototype. This detector takes an accepted email and the
claimed purpose, and outputs a verdict whether the contents of the
email match the purpose. If the verdict is negative, a warning is
shown to the user. To make this work, we allow the user to specify a
large language model provider that supports the OpenAI Chat Completion
API. We constrain the response to a JSON schema that contains either
the claimed purpose or ``other'' and a one-sentence reason. Note that
classifying email content with language models is not
novel~\cite{koide-chatspamdetector};
our contribution here is to show how state-of-the-art methods can be
integrated directly into our PoC for email prototype.

\subsection{Evaluation}
We measure the data and time overhead for our implementation workflows
and present the results for our Thunderbird extension in
Table~\ref{tab:evaluation} (top) and the results from our server code
measurements (bottom). We report all measurements as the median of 100
runs, excluding the time it takes for email delivery or the purpose
abuse detection from Section~\ref{sec:ml-detection}.

\textbf{Setup.} We test all components by deploying them in Docker on
a laptop with an Intel Core i5-10210U processor and 8 GB of RAM,
running Fedora~44. We deploy two email providers, one per user
domain, each with its own mail server and OAuth consent server, and
the newsletter server with its email sending service. We run a
headless Thunderbird~156.0 loaded with our extension and use
Marionette to instrument and control Thunderbird
programmatically. Thunderbird and the web services communicate over
loopback, while the mail servers relay emails to each other over SMTP
on an internal Docker network. The extension's DNS-over-HTTPS (DoH)
queries are answered by a local DoH server that serves the DNS zones
of our test domains. We discard 10 warm-up measurements for the
Thunderbird extension and a five-minute warm-up run of the server
workload.

\textbf{Results.}  Table~\ref{tab:evaluation} shows that the PoC
headers add between 27 and 271\,B to every email, and the Thunderbird
extension uses under 1\,MB of memory. All times reported in the table
only measure local actions such as: reading or updating the address
book, categorizing the email, adding headers, etc. The Requests column
shows whether additional network requests are necessary for sending or
receiving an email. Since network round trip time varies depending on
the connection quality, we do not report concrete numbers in the
table. The bottom half of Table~\ref{tab:evaluation} shows how long
various operations on the servers take, excluding waiting times on
network requests, broken down into handler processing time and
database time. Crucially, all
operations that are part of the \wf{send} workflow, which is run
once per message, take under 4\,ms. All other workflows run
only when consent changes.

\begin{table}[t]
  \centering
  \scriptsize
  \setlength{\tabcolsep}{3pt}
  \renewcommand{\arraystretch}{1.1}
  \caption{Overhead of our implementation (medians of 100 runs). Top:
    Thunderbird extension; bottom: server-side operations. Requests:
    queries to a DNS-over-HTTPS (DoH) server or the OAuth consent
    server (CS).}
  \label{tab:evaluation}
  \begin{tabularx}{\linewidth}{@{}l>{\raggedright\arraybackslash}Xcccr@{\,/\,}l@{}}
    \toprule
    & & \textbf{Headers} & \textbf{Send} & \textbf{Receive} & \multicolumn{2}{c@{}}{\textbf{Requests}} \\
    \textbf{Workflow} & \textbf{Message} & [B] & [ms] & [ms] & \multicolumn{2}{c@{}}{send / receive} \\
    \midrule
    \multicolumn{7}{@{}l}{\textit{vCard backend}} \\
    \wf{request} & Request email & 87 & 22 & 15 & -- & DoH \\
    \wf{request} & Grant reply & 27 & 16 & 30 & DoH & -- \\
    \wf{offer}   & Subscription confirmation & 116 & 18 & -- & -- & -- \\
    \wf{send}    & Newsletter & 182 & -- & 16 & -- & DoH \\
    \wf{send}    & User-to-user & 29 & 9.4 & 15 & -- & -- \\
    \wf{revoke}  & Revocation & 33 & 20 & -- & DoH & -- \\
    \midrule
    \multicolumn{7}{@{}l}{\textit{OAuth backend}} \\
    \wf{request} & Request email & 60 & 4.0 & 10 & CS & CS \\
    \wf{send}    & Newsletter & 271 & -- & 11 & -- & CS \\
    \wf{send}    & User-to-user & 118 & 4.3 & 10 & CS & CS \\
    \midrule
    \multicolumn{2}{@{}l}{Extension memory [MB]} & \multicolumn{5}{c@{}}{0.7 idle / 0.8 after 882 messages} \\
    \bottomrule
  \end{tabularx}

  \medskip
  \begin{tabularx}{\linewidth}{@{}>{\raggedright\arraybackslash}Xlccc@{}}
    \toprule
    & & \textbf{Processing} & \textbf{DB} & \textbf{Requests} \\
    \textbf{Operation} & \textbf{Workflow} & [ms] & [ms] & \\
    \midrule
    \multicolumn{5}{@{}l}{\textit{Newsletter server}} \\
    Receive subscription confirmation (vCard) & \wf{offer} & 33 & 32 & -- \\
    Complete authorization (OAuth) & \wf{offer} & 50 & 48 & CS \\
    Build newsletter & \wf{send} & $<$0.1 & -- & -- \\
    Receive revocation email (vCard) & \wf{revoke} & 13 & 13 & -- \\
    \midrule
    \multicolumn{5}{@{}l}{\textit{OAuth consent server}} \\
    Create grant on consent & \wf{offer} & 53 & 50 & -- \\
    Start user-to-user authorization & \wf{request} & 16 & 15 & -- \\
    Complete user-to-user authorization & \wf{request} & 35 & 33 & CS \\
    Look up grant (recipient) & \wf{send} & 2.5 & 1.1 & -- \\
    Look up grant (sender) & \wf{send} & 2.9 & 0.7 & CS \\
    Look up grant (peer consent server) & \wf{send} & 3.1 & 1.6 & -- \\
    Look up grant (newsletter) & \wf{send} & 3.1 & 1.6 & -- \\
    Withdraw one purpose & \wf{revoke} & 37 & 35 & -- \\
    Revoke grant & \wf{revoke} & 54 & 52 & -- \\
    \bottomrule
  \end{tabularx}
\end{table}

\subsection{Satisfaction of Informal Requirements}
\label{sec:inform-requ}

Our PoC for email protocol
achieves all four informal requirements specified in
Section~\ref{sec:problem-definition}:

\noindent $\bullet$ Backwards-compatibility (\textbf{BC}): PoC headers
are ignored by non-participating recipients and normal emails without
PoC headers are categorized as ``Untrusted''.

\noindent $\bullet$ Simplicity of deployment (\textbf{SD}): PoC can be
added to email clients through an extension and organizations only
need to implement a small number of processing steps. This can be
further simplified if email sending services (such as Mailgun or
Mailchimp) adopt PoC and offer it out-of-the-box.

\noindent $\bullet$ Runtime performance (\textbf{RP}): Our results
show that processing adds only tens of milliseconds on top of existing
email processing steps. This is quite small compared to the latency of
email delivery.

\noindent $\bullet$ Unilateral adoption (\textbf{UA}): Both users and
organizations can start using PoC without the buy-in from the other
side. \textbf{BC} ensures that existing email users can receive and
send both legacy email and PoC-enabled email. Organizations can offer
a fall-back for legacy email users, but are incentivized to use PoC by
the delivery guarantee (\textbf{DG}) they get if the recipient also
supports PoC.

\section{Limitations}
\label{sec:discussion}

In this section, we discuss the most important limitations of our
approach and ways to address them.

\textbf{Social engineering attacks.} Like all protocols where the user
manages their own permissions, ours is vulnerable to social
engineering attacks. A malicious party can trick a user into granting
them consent for some purpose and use it to send fraudulent
messages. While PoC makes such messages reportable, it does not
prevent them. However, compared to legacy email, PoC informs the user
if a message is from a sender with a pre-existing consent relationship
or from a sender that is asking for consent for the first time. We
expect the additional information to improve the user's recognition of
malicious communication and, thereby, to lower the likelihood of
social engineering attacks succeeding. A user study should be
conducted to confirm this.

\textbf{Additional consent constraints.} Our approach to consent is
relatively simple in that consent is either given or revoked for a
specific purpose. While this makes our implementation straightforward
and proofs easier, depending on the use case, one might want to
enhance the PoC protocol with additional constraints on the consent
grant. Time-based consent constraints, for example, consent to receive
newsletters for one month, could be introduced to reduce the chance
that a compromised organization leads to an indefinitely open attack
vector. Limiting the number or frequency of messages can also serve to
protect \UU{}s from organizations where some covert malicious
employees might try to abuse consent without notice. Other types of
restrictions can be imagined. Indeed, even entire authorization logics
could be integrated with the PoC protocol to enhance its usefulness
and security. We leave this as future work.

\textbf{Certificate of validity.} Our current design requires the
receiving side to perform validity checks for an incoming \VV{}. For
computationally limited devices, this additional workload might result
in significantly degraded performance. One way to address this is for
the sender to perform the necessary checks in advance and only send a
certificate of validity with the \VV{}. With this setup, the recipient
only needs to verify one certificate instead of performing all checks
itself. One approach is to use trusted execution environments (TEEs)
that run a well-known verification program and that are provisioned
with a trusted key. When the TEE outputs a certificate signed with the
provisioned key, a third party can verify that the program was
executed correctly as long as the TEE is not compromised.

\textbf{Emails with multiple recipients.} Our implementation can be
adapted for emails with multiple recipients that use Cc and Bcc by
changing the headers depending on the email's recipient. However, for
traditional mailing lists that are automatically distributed by a
central server, \UU{}s would give consent to the mailing list server
itself. However, a \UU{} giving consent to a mailing list server has
different semantics from a \UU{} giving consent to an organization or
another \UU{} directly. Since anyone with write access to a mailing
list can send emails to a \UU{} that consented, it potentially opens
up new ways to abuse consent and avoid accountability. Future work
concerns extensions to ensure that blame is correctly assigned in this
use case.

\section{Related Work}
\label{sec:related-work}

\input{related-work-table/related-work-table}

Many proposals to enhance the privacy and security of email have been
made since the early 2000s. Since the GDPR's adoption, research on
formal approaches to consent enforcement and purpose limitation has
also been thriving. In this section, we review existing work with
respect to the requirements in Section~\ref{sec:problem-definition}
and demonstrate that PoC fills in an important gap in the existing
literature. Table~\ref{tab:related-work} summarizes the results of our
comparison.

\textbf{Email privacy and security.}
The regulation of unwanted email was already identified as an important
(and unsolved) issue in the late 1990s.
\citeauthor{hallChannels1997}~\cite{hallChannels1997,hall1998avoid}
proposes \emph{email channels} as a mitigation strategy: different contacts
are given email addresses extended with a token, allowing the recipient to
better identify the provenance of incoming messages. The recipient's client
manages the channels, making them invisible to the user.
Two other early ideas that primarily target mass communication are
single-purpose addresses~\cite{ioannidisSinglePurposeAddresses2003}
and restrictive aliasing~\cite{gburzynskiRestrictiveAliasing2004}.
Both introduce unique email aliases that a user provides
to individual bulk senders. The aliases can later be used
for user-side policy enforcement, including imposing expiry dates or
filtering senders. These approaches enforce a simple variant of
consent-based usage that lacks a notion of purpose and does not provide
any formal guarantees.

\citeauthor{kangPrivilegeMessagingAuthorization2006}~\cite{kangPrivilegeMessagingAuthorization2006}
were among the first to identify sender authorization as a remedy
against unwanted email. Their solution, P-Messaging, associates
each email account with a set of \emph{privileges}, i.e., digital
signatures issued by trusted institutions that recipients can use
to filter emails. 
Privileges are related to our purpose-bound consent tokens,
with a crucial difference that matters for adoption:
our PoC for email protocol requires no additional PKI system to manage purposes, and
we show that the existing email infrastructure and allowlists are sufficient to
obtain formal guarantees.

ASK~\cite{paganiniASKActiveSpam2003} hinders unwanted communication by
imposing a challenge-response round on unknown senders.  Following the
introduction round, subsequent communications include a fixed token
that ensures that the email does not trigger more checks.  The paper
does not include any cryptographic mechanisms or formal security
analysis.  DOEmail~\cite{ericksonEffectivenessWhitelistingUserStudy}
relies on the same principle and assumes that a spammer is less likely
to complete a challenge than a legitimate sender. Still, its use by
over 120 users shows that allowlist-based systems can be effective and
practical. DMTP~\cite{duanDMTPControllingSpam2007} instead makes
unknown senders hold their messages until the recipient retrieves
them.
\citeauthor{wangPersonalizedEmailFiltering2013}~\cite{wangPersonalizedEmailFiltering2013}
propose to make challenges secure by including questions about the
recipient's private information; their approach triggers new privacy
concerns.
\citeauthor{vorakulpipatPoliteSenderResourcesaving2012}~\cite{vorakulpipatPoliteSenderResourcesaving2012}
and
\citeauthor{chrobokAdvantagesVulnerabilitiesPullbased}~\cite{chrobokAdvantagesVulnerabilitiesPullbased}
propose approaches in which a new sender's server first sends a
summary of incoming communications to prospective recipients for
approval. Neither binds delivery to a purpose or produces evidence of
consent.

Zmail~\cite{kuipersZmail2005} approaches spam regulation from a market
design viewpoint. Senders must pay a small amount of (virtual or real)
currency to recipients, who refund it if the email is legitimate. The
mechanism aims to increase the cost of spam, but does not by itself
prevent unwanted or fraudulent communication and provides no formal
guarantees.

Multiple approaches build on trust relationships between email
participants to curb unwanted email. Ostra~\cite{misloveOstra2008}
uses a credit system that ensures that senders who produce excessive
spam are eventually prohibited from communicating, but does not
prevent the sending of (at least small amounts of) unwanted
communication.  Reliable Email~\cite{garrissCarnegieMellonUniversity}
is an allowlisting system that populates allowlists from
friend-of-friend (FoF) relationships to create the analogue of a transitive consent
network. None of these fits the GDPR's legal framework for consent.
Additionally, overreliance on interpersonal trust relationships can
open the door to malicious behavior from other users, as the
classification of a message as `wanted' or `unwanted' is performed by
the recipient only, with no possibility of challenging baseless
claims.


Email Glass~\cite{schneiderBlockingEmailBombs2020} implements a
countermeasure against unsolicited bulk email in organizations.  Email
Glass keeps track of all recently visited websites in the user's
browser and only allows emails originating from visited domains to go
through. Our approach provides similar benefits with stronger
guarantees and without collecting any browser data.

\citeauthor{clarkSoKSecuringEmail2021}~\cite{clarkSoKSecuringEmail2021}
perform a stakeholder analysis of email security.
They identify a research gap in establishing trust
between communication partners and suggest developing further
infrastructure and protocols as a potential solution.

\textbf{Consent and purpose enforcement.}
The idea of Proof of Consent (PoC) predates the GDPR.
\citeauthor{pohlsVerifiableRevocableExpression2008}~\cite{pohlsVerifiableRevocableExpression2008}
describes an approach to generating verifiable proofs of consent that
supports data aggregation and a web-PKI-inspired revocation
mechanism. \citeauthor{byunPurposeBasedAccess2008}~\cite{byunPurposeBasedAccess2008}
identify that purpose plays a critical role in access control models
designed to protect users' data privacy. Instead of marking every data
element of a database with a security level, as is done in multi-level
secure databases, they mark each element with an intended-usage
purpose. Combining this with an extension of RBAC roles with a notion of
conditional roles allows them to specify policies that determine if a
specific role can access a database element for some
purpose. In a similar line of work,
\citeauthor{masoumzadehPuRBACPurposeAwareRoleBased2008}~\cite{masoumzadehPuRBACPurposeAwareRoleBased2008}
enhance traditional RBAC roles with purpose and permissions and
introduce a general concept of conditional constraints,
pre-obligations, and post-obligations.

Since 2016, a large body of research has been devoted to modeling and
enforcing consent requirements as found in the GDPR. Next, we briefly
review formal approaches to this problem, and refer to existing
surveys (e.g.,~\cite{birrell2024sok}) for a more comprehensive
overview.  \citeauthor{basinOnPurpose2018}~\cite{basinOnPurpose2018}
propose one of the earliest models of GDPR compliance for business
processes and suggest ways to verify adherence to consent obligations.
\citeauthor{truongGDPRBlockchain2020}~\cite{truongGDPRBlockchain2020}
develop a well-cited approach to consent management based on
distributed ledgers, which however inherits the privacy concerns
inherent to blockchain
infrastructure. \citeauthor{bonattiSPECIAL2020}~\cite{bonattiSPECIAL2020}
propose SPECIAL, a domain-specific language for expressing privacy
policies, and use it to automate compliance checks.
\citeauthor{krstic2024model}~\cite{krstic2024model} extend the
well-known Model-Driven Security (MDS) paradigm to Model-Driven
Privacy by extending it with purposes and a consent store, and use it
to generate privacy-compliant code stubs.
WebTTC+~\cite{hubletEnforcingGDPR2024} uses a temporal-logic
specification of a fragment of the GDPR and instrumentation hooks to
make web applications comply with simplified consent requirements.  In
a follow-up work, the same authors develop a large formalization of
the GDPR in the \textsc{Lex} legal specification
language~\cite{hublet2026lex} and use it to make web applications
compliant.  \citeauthor{pardoModelCheckingConsent2024} model-check the
implementation of consent requirements in models of applications
against privacy policies written in the \textsc{Pilot}
language~\cite{pardoModelCheckingConsent2024}.  These approaches
primarily target non-malicious developers, and none of them directly
addresses email communication. Concurrently,
XCIM~\cite{saez-xcim-draft} specifies consent attestations for email
that are signed by a trusted third party. It does not bind individual
messages to a purpose and comes without a formal analysis.



\section{Conclusion}
\label{sec:conclusion}

Current email filters can only guess whether a user wants to receive a
message or not, and give senders no way to show proof of the
recipient's consent. To address both issues, we defined requirements
for a Proof of Consent protocol from the GDPR and ePrivacy Directive,
presented a general PoC protocol and its specialization to email
communication, and proved both protocols correct in Tamarin.
Our prototype shows that PoC
for email is backwards-compatible with existing email, adoptable
without buy-in from major email providers, and only adds tens of
milliseconds and a few hundred bytes of overhead per message. Future
work includes conducting user studies to measure how separating
first-contact interaction from further exchanges helps users spot malicious
communication, developing technical standards, and analyzing the security
of PoC for mailing lists.




\printbibliography

\end{document}

%% file: related-work-table/related-work-table.tex
\DeclareRobustCommand{\fullc}{\tikz[baseline=-0.6ex]\fill (0,0) circle (0.6ex);}
\DeclareRobustCommand{\halfc}{\tikz[baseline=-0.6ex]{\draw (0,0) circle (0.6ex);
    \fill (0,0) -- (90:0.6ex) arc (90:270:0.6ex) -- cycle;}}
\DeclareRobustCommand{\halfh}{\halfc\rlap{$^{\dagger}$}}
\DeclareRobustCommand{\emptyc}{\tikz[baseline=-0.6ex]\draw (0,0) circle (0.6ex);}
\DeclareRobustCommand{\unkc}{?}
\DeclareRobustCommand{\nac}{--}
\definecolor{rwemail}{RGB}{226,236,250}
\definecolor{rwconsent}{RGB}{253,236,220}
\definecolor{rwours}{RGB}{222,242,222}
\providecommand{\ml}[1]{\textcolor{red}{#1}}

\begin{table}[t]
  \centering
  \small
  \setlength{\tabcolsep}{1pt}
  \renewcommand{\arraystretch}{1.0}
  \caption{Comparison with related work with respect to the requirements of
    Table~\ref{tab:overview-table} (without the existence requirements),
    formal verification (FV), and the existence of an implementation (Impl).
    EM: email is an explicitly stated target of the work.
    \fullc{}~fulfilled, \halfc{}~partially fulfilled
    (\halfc$^{\dagger}$~only if all involved parties are honest), \emptyc{}~not
    fulfilled or not addressed, \unkc{}~unclear, \nac{}~not applicable (the work governs
    data processing, not message delivery). Rows are shaded by group:
    email authorization and filtering, consent and purpose-based
    enforcement, and this work.
    }
  \label{tab:related-work}
  \scalebox{.8}{
  \begin{minipage}{0.8\textwidth}
  \begin{tabular}{lllc@{\hspace{1pt}}*{4}{c}@{\hspace{1pt}}*{4}{c}@{\hspace{1pt}}cc}
    \toprule
    \textbf{Work} & & & \textbf{EM} & \textbf{CP} & \textbf{CD} & \textbf{DG} & \textbf{CA}
    & \textbf{BC} & \textbf{SD} & \textbf{RP} & \textbf{UA}
    & \textbf{FV} & \textbf{Impl} \\
    \midrule
    \rowcolor{rwemail}\multicolumn{14}{l}{\emph{Email authorization and filtering}} \\
    \rowcolor{rwemail}Channels & 1997 & \cite{hallChannels1997} & \fullc
      & \halfc & \emptyc & \halfc & \emptyc & \fullc & \halfc & \unkc & \fullc & \emptyc & \fullc \\
    \rowcolor{rwemail}ASK & 2003 & \cite{paganiniASKActiveSpam2003} & \fullc
      & \emptyc & \emptyc & \fullc & \emptyc & \fullc & \fullc & \fullc & \fullc & \emptyc & \fullc \\
    \rowcolor{rwemail}Single-purpose addresses & 2003 & \cite{ioannidisSinglePurposeAddresses2003} & \fullc
      & \halfc & \emptyc & \halfc & \emptyc & \fullc & \fullc & \unkc & \fullc & \emptyc & \fullc \\
   \rowcolor{rwemail}Restrictive aliasing & 2004 & \cite{gburzynskiRestrictiveAliasing2004} & \fullc
      & \halfc & \emptyc & \halfc & \emptyc & \fullc & \halfc & \halfc & \fullc & \emptyc & \fullc \\
    \rowcolor{rwemail}Zmail & 2005 & \cite{kuipersZmail2005} & \fullc
      & \emptyc & \emptyc & \emptyc & \emptyc & \emptyc & \emptyc & \unkc & \emptyc & \emptyc & \emptyc \\
    \rowcolor{rwemail}RE: & 2006 & \cite{garrissCarnegieMellonUniversity} & \fullc
      & \halfc & \emptyc & \fullc & \emptyc & \fullc & \emptyc & \halfc & \emptyc & \halfc & \fullc \\
    \rowcolor{rwemail}P-Messaging & 2006 & \cite{kangPrivilegeMessagingAuthorization2006} & \fullc
      & \halfc & \emptyc & \emptyc & \emptyc & \halfc & \emptyc & \fullc & \emptyc & \emptyc & \fullc \\
    \rowcolor{rwemail}DMTP & 2007 & \cite{duanDMTPControllingSpam2007} & \fullc
      & \halfc & \emptyc & \fullc & \emptyc & \halfc & \halfc & \unkc & \fullc & \emptyc & \emptyc \\
    \rowcolor{rwemail}DOEmail & 2008 & \cite{ericksonEffectivenessWhitelistingUserStudy} & \fullc
      & \halfc & \emptyc & \fullc & \emptyc & \fullc & \halfc & \unkc & \fullc & \emptyc & \fullc \\
    \rowcolor{rwemail}Ostra & 2008 & \cite{misloveOstra2008} & \fullc
      & \emptyc & \emptyc & \emptyc & \emptyc & \emptyc & \emptyc & \halfc & \emptyc & \emptyc & \fullc \\
    \rowcolor{rwemail}Chrobok et al. & 2010 & \cite{chrobokAdvantagesVulnerabilitiesPullbased} & \fullc
      & \emptyc & \emptyc & \emptyc & \emptyc & \halfc & \halfc & \unkc & \emptyc & \emptyc & \emptyc \\
    \rowcolor{rwemail}Polite Sender & 2012 & \cite{vorakulpipatPoliteSenderResourcesaving2012} & \fullc
      & \halfc & \emptyc & \halfc & \emptyc & \fullc & \fullc & \unkc & \fullc & \emptyc & \fullc \\
    \rowcolor{rwemail}Wang et al. & 2013 & \cite{wangPersonalizedEmailFiltering2013} & \fullc
      & \halfc & \emptyc & \halfc & \emptyc & \unkc & \emptyc & \unkc & \halfc & \emptyc & \fullc \\
    \rowcolor{rwemail}Email Glass & 2020 & \cite{schneiderBlockingEmailBombs2020} & \fullc
      & \emptyc & \emptyc & \emptyc & \emptyc & \fullc & \halfc & \unkc & \fullc & \emptyc & \fullc \\
    \rowcolor{rwemail}XCIM & 2026 & \cite{saez-xcim-draft} & \fullc
      & \halfc & \halfc & \emptyc & \emptyc & \fullc & \emptyc & \unkc & \emptyc & \emptyc & \halfc \\
    \midrule
    \rowcolor{rwconsent}\multicolumn{14}{l}{\emph{Consent and purpose-based enforcement}} \\
    \rowcolor{rwconsent}Pöhls & 2008 & \cite{pohlsVerifiableRevocableExpression2008} & \emptyc
      & \halfh & \fullc & \nac & \halfc & \nac & \emptyc & \halfc & \emptyc & \emptyc & \halfc \\
    \rowcolor{rwconsent}PBAC & 2008 & \cite{byunPurposeBasedAccess2008} & \emptyc
      & \halfh & \emptyc & \nac & \emptyc & \nac & \halfc & \halfc & \fullc & \emptyc & \halfc \\
    \rowcolor{rwconsent}PuRBAC & 2008 & \cite{masoumzadehPuRBACPurposeAwareRoleBased2008} & \emptyc
      & \halfh & \emptyc & \nac & \emptyc & \nac & \unkc & \unkc & \fullc & \emptyc & \emptyc \\
    \rowcolor{rwconsent}Basin et al. & 2018 & \cite{basinOnPurpose2018} & \emptyc
      & \halfh & \emptyc & \nac & \emptyc & \nac & \halfc & \fullc & \fullc & \halfc & \emptyc \\
    \rowcolor{rwconsent}Truong et al. & 2020 & \cite{truongGDPRBlockchain2020} & \emptyc
      & \halfc & \halfc & \nac & \halfc & \nac & \emptyc & \emptyc & \emptyc & \emptyc & \fullc \\
    \rowcolor{rwconsent}SPECIAL & 2020 & \cite{bonattiSPECIAL2020} & \emptyc
      & \halfh & \halfh & \nac & \emptyc & \nac & \halfc & \fullc  & \fullc & \halfc & \fullc \\
    \rowcolor{rwconsent}Model-Driven Privacy & 2024 & \cite{krstic2024model} & \emptyc
      & \halfh & \halfh & \nac & \emptyc & \nac & \halfc & \fullc & \fullc & \halfc & \fullc \\
    \rowcolor{rwconsent}WebTTC+ & 2024 & \cite{hubletEnforcingGDPR2024} & \emptyc
      & \halfh & \halfh & \nac & \emptyc & \nac & \emptyc & \halfc & \halfc & \halfc & \fullc \\
    \rowcolor{rwconsent}\textsc{Pilot} & 2024 & \cite{pardoModelCheckingConsent2024} & \emptyc
      & \halfh & \emptyc & \nac & \emptyc & \nac & \halfc & \fullc & \fullc & \halfc & \emptyc \\
    \rowcolor{rwconsent}\textsc{Lex} & 2026 & \cite{hublet2026lex} & \emptyc
      & \halfh & \halfh & \nac & \emptyc & \nac & \emptyc & \fullc & \halfc & \halfc & \fullc \\
    \midrule
    \rowcolor{rwours}\textbf{PoC (this work)} & & & \fullc
      & \fullc & \fullc & \fullc & \fullc & \fullc & \fullc & \fullc & \fullc & \fullc & \fullc \\
    \bottomrule
  \end{tabular}
  \end{minipage}}
\end{table}


%% file: refs.bib
@inproceedings{birrell2024sok,
  title={{SoK}: Technical implementation and human impact of internet privacy regulations},
  author={Birrell, Eleanor and Rodolitz, Jay and Ding, Angel and Lee, Jenna and McReynolds, Emily and Hutson, Jevan and Lerner, Ada},
  booktitle={2024 IEEE Symposium on Security and Privacy (SP)},
  pages={673--696},
  year={2024},
  organization={IEEE},
  doi={10.1109/SP54263.2024.00206}
}

@article{sakaSoKGroupingSpam2025a,
  title =        {{{SoK}}: {{Grouping Spam}} and {{Phishing Email
                  Threats}} for {{Smarter Security}}},
  shorttitle =   {{{SoK}}},
  author =       {Saka, Tarini and Vaniea, Kami and Kökciyan, Nadin},
  date =         {2025},
  journaltitle = {IEEE Access},
  volume =       {13},
  pages =        {54938--54959},
  issn =         {2169-3536},
  doi =          {10.1109/ACCESS.2025.3555157},
}

@article{kubicekCheckingWebsitesGDPR2022,
  title =        {Checking {{Websites}}’ {{GDPR Consent Compliance}}
                  for {{Marketing Emails}}},
  author =       {Kubíček, Karel and Merane, Jakob and Cotrini, Carlos
                  and Stremitzer, Alexander and Bechtold, Stefan and
                  Basin, David},
  date =         {2022},
  journaltitle = {Proceedings on Privacy Enhancing Technologies},
  volume =       {2022},
  number =       {2},
  pages =        {282--303},
  issn =         {2299-0984},
  doi =          {10.2478/popets-2022-0046},
}

@report{rfc6376,
  type =         {Request for Comments},
  title =        {{{DomainKeys Identified Mail}} ({{DKIM}}) {{Signatures}}},
  author =       {Crocker, Dave and Hansen, Tony and Kucherawy, Murray},
  date =         {2011-09},
  number =       {RFC 6376},
  institution =  {Internet Engineering Task Force},
  doi =          {10.17487/RFC6376},
}

@report{rfc9989,
  type =         {Request for Comments},
  title =        {{{Domain-Based Message Authentication}}, {{Reporting}}, and {{Conformance}} ({{DMARC}})},
  author =       {Herr, Todd and Levine, John},
  date =         {2026-05},
  number =       {RFC 9989},
  institution =  {Internet Engineering Task Force},
  doi =          {10.17487/RFC9989},
}

@report{OAuth,
  type =         {Request for Comments},
  title =        {The {{OAuth}} 2.0 {{Authorization Framework}}},
  author =       {Hardt, Dick},
  date =         {2012-10},
  number =       {RFC 6749},
  institution =  {Internet Engineering Task Force},
  doi =          {10.17487/RFC6749},
  pagetotal =    {76},
}

@report{rfc7009,
  type =         {Request for Comments},
  title =        {{{OAuth}} 2.0 {{Token Revocation}}},
  author =       {Lodderstedt, Torsten and Dronia, Stefanie and Scurtescu, Marius},
  date =         {2013-08},
  number =       {RFC 7009},
  institution =  {Internet Engineering Task Force},
  doi =          {10.17487/RFC7009},
}

@report{OAuth-DCR,
  type =         {Request for Comments},
  title =        {{{OAuth}} 2.0 {{Dynamic Client Registration Protocol}}},
  author =       {Richer, Justin and Jones, Michael B. and Bradley,
                  John and Machulak, Maciej and Hunt, Phil},
  date =         {2015-07},
  number =       {RFC 7591},
  institution =  {Internet Engineering Task Force},
  doi =          {10.17487/RFC7591},
  pagetotal =    {39},
}

@report{OAuth-RAR,
  type =         {Request for Comments},
  title =        {{{OAuth}} 2.0 {{Rich Authorization Requests}}},
  author =       {Lodderstedt, Torsten and Richer, Justin and
                  Campbell, Brian},
  date =         {2023-05},
  number =       {RFC 9396},
  institution =  {Internet Engineering Task Force},
  doi =          {10.17487/RFC9396},
  pagetotal =    {38},
}

@report{rfc7662,
  type =         {Request for Comments},
  title =        {{{OAuth}} 2.0 {{Token Introspection}}},
  author =       {Richer, Justin},
  date =         {2015-10},
  number =       {RFC 7662},
  institution =  {Internet Engineering Task Force},
  doi =          {10.17487/RFC7662},
}

@report{OAuth-token-exchange,
  type =         {Request for Comments},
  title =        {{{OAuth}} 2.0 {{Token Exchange}}},
  author =       {Jones, Michael B. and Nadalin, Anthony and
                  Campbell, Brian and Bradley, John and Mortimore,
                  Chuck},
  date =         {2020-01},
  number =       {RFC 8693},
  institution =  {Internet Engineering Task Force},
  doi =          {10.17487/RFC8693},
}

@report{keytrans-architecture-draft,
  type =         {Internet-Draft},
  title =        {{{Key Transparency Architecture}}},
  author =       {McMillion, Brendan},
  date =         {2026-11-01},
  number =       {draft-ietf-keytrans-architecture-11},
  institution =  {Internet Engineering Task Force},
  note =         {Work in progress},
  url =
                  {https://datatracker.ietf.org/doc/draft-ietf-keytrans-architecture/11/},
  urldate =      {2026-11-03},
  pagetotal =    {29},
}

@report{saez-xcim-draft,
  type =         {Internet-Draft},
  title =        {{{eXplicit Consent-Identified Mail}} ({{XCIM}})},
  author =       {Saez, Damian},
  date =         {2026-10-26},
  number =       {draft-saez-xcim-04},
  institution =  {Internet Engineering Task Force},
  note =         {Work in progress},
  url =          {https://datatracker.ietf.org/doc/draft-saez-xcim/04/},
  urldate =      {2026-11-15},
}

@inproceedings{phishing-organizations,
  title =        {Phishing in {{Organizations}}: {{Findings}} from a
                  {{Large-Scale}} and {{Long-Term Study}}},
  shorttitle =   {Phishing in {{Organizations}}},
  booktitle =    {2022 {{IEEE Symposium}} on {{Security}} and
                  {{Privacy}} ({{SP}})},
  author =       {Lain, Daniele and Kostiainen, Kari and Čapkun,
                  Srdjan},
  date =         {2022-05},
  pages =        {842--859},
  issn =         {2375-1207},
  doi =          {10.1109/SP46214.2022.9833766},
  eventtitle =   {2022 {{IEEE Symposium}} on {{Security}} and
                  {{Privacy}} ({{SP}})},
}

@report{ftc-sentinel-2024,
  title =        {Consumer {{Sentinel Network Data Book}} 2024},
  author =       {{Federal Trade Commission}},
  date =         {2025-03},
  institution =  {Federal Trade Commission},
  url =
                  {https://www.ftc.gov/system/files/ftc_gov/pdf/csn-annual-data-book-2024.pdf},
  urldate =      {2026-11-15},
}

@legal{GDPR2016,
  title = "{Regulation (EU) 2016/679 of the European Parliament and of the Council of 27 April 2016 on the protection of natural persons with regard to the processing of personal data and on the free movement of such data (General Data Protection Regulation)}",
  institution = "European Union",
  year = "2016",
  number = "2016/679",
  url = "https://eur-lex.europa.eu/eli/reg/2016/679/oj",
  note = "Official Journal of the European Union, L119/1, 4 May 2016"
}

@legal{ePD2002,
  title = "{Directive 2002/58/EC of the European Parliament and of the Council of 12 July 2002 concerning the processing of personal data and the protection of privacy in the electronic communications sector (ePrivacy Directive)}",
  institution = "European Union",
  year = "2002",
  number = "2002/58/EC",
  url = "https://eur-lex.europa.eu/legal-content/EN/TXT/?uri=celex%3A32002L0058",
  note = "Official Journal of the European Communities, L201/37, 31 July 2002"
}

@misc{Jourova2018,
  author       = {{European Parliament}},
  title        = {Parliamentary question E-007174/2017(ASW) on the definition of personal data under {GDPR}, including email addresses},
  howpublished = {Answer given by Ms Jourová on behalf of the Commission},
  year         = {2018},
  month        = feb,
  note         = {21 February 2018},
  url          = {https://www.europarl.europa.eu/doceo/document/E-8-2017-007174_EN.html},
  institution  = {European Parliament}
}

@book{Paal2021,
  editor    = {Boris P. Paal and Daniel A. Pauly},
  title     = {Datenschutz-Grundverordnung Bundesdatenschutzgesetz},
  series    = {Beck'sche Kompakt-Kommentare},
  edition   = {3},
  year      = {2021},
  publisher = {C.H. Beck},
}

@article{Rustad2019,
  title={Towards a global data privacy standard},
  author={Rustad, Michael L and Koenig, Thomas H},
  journal={Fla. L. Rev.},
  volume={71},
  pages={365},
  year={2019},
}

@legal{can-spam-act-2003,
  title        = {Controlling the Assault of Non-Solicited Pornography and Marketing Act of 2003 ({CAN-SPAM} Act of 2003)},
  howpublished = {Public Law 108-187, 108th Congress},
  year         = 2003,
  note         = {Enacted December 16, 2003. Available at U.S. Government Publishing Office: \url{https://www.govinfo.gov/link/plaw/108/public/187}},
  institution  = {United States Congress},
}

@online{google-spam-blocking-percentage,
  title =        {Email Scams Surge over the Holiday — Here’s How
                  {{Gmail}} Keeps You Safe},
  date =         {2024-12-18},
  url =
                  {https://blog.google/products/gmail/gmail-holidays-2024-spam-scam/},
  urldate =      {2025-11-04},
  langid =       {american},
  organization = {Google},
}

@online{EmailsSentDay,
  title =        {Emails Sent per Day 2028},
  url =
                  {https://www.statista.com/statistics/456500/daily-number-of-e-mails-worldwide/},
  urldate =      {2025-11-04},
  langid =       {english},
  organization = {Statista},
}

@online{EmailSenderGuidelines,
  title =        {Email Sender Guidelines - {{Gmail Help}}},
  url =          {https://support.google.com/mail/answer/81126?hl=en},
  urldate =      {2026-11-18},
}

@online{NewGmailProtections2023,
  title =        {New {{Gmail}} Protections for a Safer, Less Spammy
                  Inbox},
  date =         {2023-10-03},
  url =
                  {https://blog.google/products/gmail/gmail-security-authentication-spam-protection/},
  urldate =      {2025-11-04},
  langid =       {american},
  organization = {Google},
}

@online{GlobalPhishingEmailCategories,
  title =        {Global Phishing E-Mail Categories 2025},
  url =
                  {https://www.statista.com/statistics/1622372/global-phishing-email-categories/},
  urldate =      {2025-11-03},
  langid =       {english},
  organization = {Statista},
}

@incollection{hubletEnforcingGDPR2024,
  title =        {Enforcing the {{GDPR}}},
  booktitle =    {Computer {{Security}} – {{ESORICS}} 2023},
  author =       {Hublet, François and Basin, David and Krstić, Srđan},
  editor =       {Tsudik, Gene and Conti, Mauro and Liang, Kaitai and
                  Smaragdakis, Georgios},
  date =         {2024},
  volume =       {14345},
  pages =        {400--422},
  publisher =    {Springer Nature Switzerland},
  location =     {Cham},
  doi =          {10.1007/978-3-031-51476-0_20},
  isbn =         {978-3-031-51475-3 978-3-031-51476-0},
  langid =       {english},
}

@inproceedings{clarkSoKSecuringEmail2021,
  title =        {{{SoK}}: {{Securing Email}}—{{A Stakeholder-Based
                  Analysis}}},
  shorttitle =   {{{SoK}}},
  booktitle =    {Financial {{Cryptography}} and {{Data Security}}},
  author =       {Clark, Jeremy and family=Oorschot, given=P. C.,
                  prefix=van, useprefix=true and Ruoti, Scott and
                  Seamons, Kent and Zappala, Daniel},
  editor =       {Borisov, Nikita and Diaz, Claudia},
  date =         {2021},
  pages =        {360--390},
  publisher =    {Springer},
  location =     {Berlin, Heidelberg},
  doi =          {10.1007/978-3-662-64322-8_18},
  isbn =         {978-3-662-64322-8},
  langid =       {english}
}

@inproceedings{masoumzadehPuRBACPurposeAwareRoleBased2008,
  title =        {{{PuRBAC}}: {{Purpose-Aware Role-Based Access
                  Control}}},
  shorttitle =   {{{PuRBAC}}},
  booktitle =    {On the {{Move}} to {{Meaningful Internet Systems}}:
                  {{OTM}} 2008},
  author =       {Masoumzadeh, Amirreza and Joshi, James B. D.},
  editor =       {Meersman, Robert and Tari, Zahir},
  date =         {2008},
  pages =        {1104--1121},
  publisher =    {Springer},
  location =     {Berlin, Heidelberg},
  doi =          {10.1007/978-3-540-88873-4_12},
  isbn =         {978-3-540-88873-4},
  langid =       {english},
}

@inproceedings{garrissCarnegieMellonUniversity,
  title =        {{{RE}}: {{Reliable Email}}},
  author =       {Garriss, Scott and Kaminsky, Michael and Freedman,
                  Michael J and Karp, Brad and Mazières, David and Yu,
                  Haifeng},
  date =         {2006},
  booktitle =    {3rd {USENIX} Symposium on Networked Systems Design and
                  Implementation ({NSDI} '06)},
  publisher =    {USENIX Association},
  pages =        {297--310},
  url =          {https://www.usenix.org/conference/nsdi-06/re-reliable-email},
  langid =       {english},
}

@inproceedings{kangPrivilegeMessagingAuthorization2006,
  title =        {Privilege Messaging: An Authorization Framework over
                  Email Infrastructure},
  shorttitle =   {Privilege Messaging},
  booktitle =    {Proceedings of the 20th Conference on {{Large
                  Installation System Administration}}},
  author =       {Kang, Brent ByungHoon and Singaraju, Gautam and
                  Jain, Sumeet},
  date =         {2006-12-03},
  series =       {{{LISA}} '06},
  pages =        {1--16},
  publisher =    {USENIX Association},
  location =     {USA},
  url =          {https://www.usenix.org/legacy/events/lisa06/tech/kang.html},
}

@inproceedings{schneiderBlockingEmailBombs2020,
  title =        {Blocking {{Email Bombs}} with {{Email Glass}}},
  booktitle =    {{{GLOBECOM}} 2020 - 2020 {{IEEE Global
                  Communications Conference}}},
  author =       {Schneider, Markus and Shulman, Haya and Waidner,
                  Michael},
  date =         {2020-12},
  pages =        {1--6},
  issn =         {2576-6813},
  doi =          {10.1109/GLOBECOM42002.2020.9322348},
  eventtitle =   {{{GLOBECOM}} 2020 - 2020 {{IEEE Global
                  Communications Conference}}},
}

@article{wangPersonalizedEmailFiltering2013,
  title =        {Personalized {{E-mail Filtering System Based}} on
                  {{Usage Control}}},
  author =       {Wang, Changda and Gong, Tingting and Ghann,
                  Patricia},
  date =         {2013-04-01},
  journaltitle = {Journal of Software},
  shortjournal = {JSW},
  volume =       {8},
  number =       {4},
  pages =        {860--867},
  issn =         {1796-217X},
  url =          {https://www.jsoftware.us/vol8/jsw0804-13.pdf},
  langid =       {english},
}

@article{vorakulpipatPoliteSenderResourcesaving2012,
  title =        {Polite Sender: {{A}} Resource-Saving Spam Email
                  Countermeasure Based on Sender Responsibilities and
                  Recipient Justifications},
  shorttitle =   {Polite Sender},
  author =       {Vorakulpipat, Chalee and Visoottiviseth, Vasaka and
                  Siwamogsatham, Siwaruk},
  date =         {2012-05-01},
  journaltitle = {Computers \& Security},
  shortjournal = {Computers \& Security},
  volume =       {31},
  number =       {3},
  pages =        {286--298},
  issn =         {0167-4048},
  doi =          {10.1016/j.cose.2012.01.007},
}

@inproceedings{chrobokAdvantagesVulnerabilitiesPullbased,
  title =        {Advantages and Vulnerabilities of Pull-Based
                  Email-Delivery},
  author =       {Chrobok, Natascha and Trotman, Andrew and O’Keefe,
                  Richard},
  date =         {2010},
  booktitle =    {Proceedings of the Eighth Australasian Conference on
                  Information Security - Volume 105},
  editor =       {Boyd, Colin and Susilo, Willy},
  series =       {{{AISC}} '10},
  publisher =    {Australian Computer Society, Inc.},
  location =     {AUS},
  venue =        {Brisbane, Australia},
  pages =        {22--31},
  isbn =         {9781920682866},
  url =          {https://dl.acm.org/doi/10.5555/1862266.1862272},
  langid =       {english},
}

@inproceedings{pohlsVerifiableRevocableExpression2008,
  title =        {Verifiable and {{Revocable Expression}} of
                  {{Consent}} to {{Processing}} of {{Aggregated
                  Personal Data}}},
  booktitle =    {Information and {{Communications Security}}},
  author =       {Pöhls, Henrich C.},
  editor =       {Chen, Liqun and Ryan, Mark D. and Wang, Guilin},
  date =         {2008},
  pages =        {279--293},
  publisher =    {Springer},
  location =     {Berlin, Heidelberg},
  doi =          {10.1007/978-3-540-88625-9_19},
  isbn =         {978-3-540-88625-9},
  langid =       {english},
}

@article{duanDMTPControllingSpam2007,
  title =        {{{DMTP}}: {{Controlling}} Spam through Message
                  Delivery Differentiation},
  shorttitle =   {{{DMTP}}},
  author =       {Duan, Zhenhai and Dong, Yingfei and Gopalan, Kartik},
  date =         {2007-07},
  journaltitle = {Computer Networks},
  shortjournal = {Computer Networks},
  volume =       {51},
  number =       {10},
  pages =        {2616--2630},
  issn =         {13891286},
  doi =          {10.1016/j.comnet.2006.11.015},
  langid =       {english},
}

@inproceedings{paganiniASKActiveSpam2003,
  title =        {{{ASK}}: {{Active Spam Killer}}},
  shorttitle =   {{{ASK}}},
  author =       {Paganini, Marco},
  booktitle =    {Proceedings of the {{FREENIX Track}}: 2003 {{USENIX
                  Annual Technical Conference}}},
  publisher =    {USENIX Association},
  date =         {2003},
  pages =        {51--62},
  url =
                  {https://www.usenix.org/conference/2003-usenix-annual-technical-conference/ask-active-spam-killer},
  langid =       {english},
}

@inproceedings{ericksonEffectivenessWhitelistingUserStudy,
  title =        {The {{Effectiveness}} of {{Whitelisting}}: A
                  {{User-Study}}},
  author =       {Erickson, David and Casado, Martín and McKeown,
                  Nick},
  date =         {2008-08},
  booktitle =    {{CEAS} 2008 -- The Fifth Conference on Email and
                  Anti-Spam},
  location =     {Mountain View, CA, USA},
  url =          {https://www.ceas.cc/2008/papers/ceas2008-paper-20.pdf},
  langid =       {english},
}

@article{byunPurposeBasedAccess2008,
  title =        {Purpose Based Access Control for Privacy Protection
                  in Relational Database Systems},
  author =       {Byun, Ji-Won and Li, Ninghui},
  date =         {2008-07-01},
  journaltitle = {The VLDB Journal},
  shortjournal = {The VLDB Journal},
  volume =       {17},
  number =       {4},
  pages =        {603--619},
  issn =         {0949-877X},
  doi =          {10.1007/s00778-006-0023-0},
  langid =       {english},
}

@inproceedings{tamarin-TLS,
  title =        {A {{Comprehensive Symbolic Analysis}} of {{TLS}}
                  1.3},
  booktitle =    {Proceedings of the 2017 {{ACM SIGSAC Conference}} on
                  {{Computer}} and {{Communications Security}}},
  author =       {Cremers, Cas and Horvat, Marko and Hoyland, Jonathan
                  and Scott, Sam and {van der Merwe}, Thyla},
  date =         {2017-10-30},
  pages =        {1773--1788},
  publisher =    {Association for Computing Machinery},
  location =     {New York, NY, USA},
  doi =          {10.1145/3133956.3134063},
  eventtitle =   {{{CCS}} '17: 2017 {{ACM SIGSAC Conference}} on
                  {{Computer}} and {{Communications Security}}},
  isbn =         {978-1-4503-4946-8},
  langid =       {english},
}

@inproceedings{tamarin-5G,
  title =        {A {{Formal Analysis}} of {{5G Authentication}}},
  booktitle =    {Proceedings of the 2018 {{ACM SIGSAC Conference}} on
                  {{Computer}} and {{Communications Security}}},
  author =       {Basin, David and Dreier, Jannik and Hirschi, Lucca
                  and Radomirovic, Saša and Sasse, Ralf and Stettler,
                  Vincent},
  date =         {2018-10-15},
  series =       {{{CCS}} '18},
  pages =        {1383--1396},
  publisher =    {Association for Computing Machinery},
  location =     {New York, NY, USA},
  doi =          {10.1145/3243734.3243846},
  isbn =         {978-1-4503-5693-0},
}

@book{basin2025modeling,
  title={Modeling and Analyzing Security Protocols with {Tamarin}: A Comprehensive Guide},
  author={Basin, David and Cremers, Cas and Dreier, Jannik and Sasse, Ralf},
  year={2026},
  series={Information Security and Cryptography},
  publisher={Springer},
  doi={10.1007/978-3-031-90936-8}
}

@inproceedings{basinEMVStandardBreak2021,
  title =        {The {{EMV Standard}}: {{Break}}, {{Fix}},
                  {{Verify}}},
  shorttitle =   {The {{EMV Standard}}},
  booktitle =    {2021 {{IEEE Symposium}} on {{Security}} and
                  {{Privacy}} ({{SP}})},
  author =       {Basin, David and Sasse, Ralf and Toro-Pozo, Jorge},
  date =         {2021-05},
  pages =        {1766--1781},
  publisher =    {IEEE},
  location =     {San Francisco, CA, USA},
  doi =          {10.1109/SP40001.2021.00037},
  eventtitle =   {2021 {{IEEE Symposium}} on {{Security}} and
                  {{Privacy}} ({{SP}})},
  isbn =         {978-1-7281-8934-5},
}

@inproceedings{kuipersZmail2005,
  title =        {Zmail: Zero-Sum Free Market Control of Spam},
  booktitle =    {25th {IEEE} International Conference on Distributed
                  Computing Systems Workshops},
  author =       {Kuipers, B. J. and Liu, A. X. and Gautam, A. and
                  Gouda, M. G.},
  publisher =    {IEEE},
  date =         {2005},
  pages =        {20--26},
  doi =          {10.1109/ICDCSW.2005.144},
}

@inproceedings{pardoModelCheckingConsent2024,
  title =        {Model-Checking the Implementation of Consent},
  booktitle =    {Software Engineering and Formal Methods ({SEFM} 2024)},
  author =       {Pardo, Raúl and Le Métayer, Daniel},
  editor =       {Madeira, Alexandre and Knapp, Alexander},
  series =       {Lecture Notes in Computer Science},
  volume =       {15280},
  publisher =    {Springer},
  date =         {2024},
  pages =        {253--271},
  doi =          {10.1007/978-3-031-77382-2_15},
}

@incollection{hallChannels1997,
  title =        {Channels: Avoiding Unwanted Electronic Mail},
  booktitle =    {Network Threats},
  author =       {Hall, Robert J.},
  series =       {DIMACS Series in Discrete Mathematics and Theoretical
                  Computer Science},
  volume =       {38},
  publisher =    {American Mathematical Society},
  date =         {1997},
  pages =        {85--101},
  doi =          {10.1090/dimacs/038/09},
}

@article{hall1998avoid,
  title={How to avoid unwanted email},
  author={Hall, Robert J},
  journal={Communications of the ACM},
  volume={41},
  number={3},
  pages={88--95},
  year={1998},
  publisher={ACM, New York, NY, USA},
  doi={10.1145/272287.272329}
}

@inproceedings{ioannidisSinglePurposeAddresses2003,
  title =        {Fighting Spam by Encapsulating Policy in Email Addresses},
  booktitle =    {Network and Distributed System Security Symposium
                  ({NDSS})},
  author =       {Ioannidis, John},
  date =         {2003-02},
  url =
                  {https://www.ndss-symposium.org/wp-content/uploads/2017/09/Fighting-Spam-by-Encapsulating-Policy-in-Email-Addresses-John-Ioannidis.pdf},
}

@article{krstic2024model,
  title={Model-driven privacy},
  author={Krsti{\'c}, Sr{\dj}an and Nguyen, Hoang and Basin, David},
  journal={Proceedings on Privacy Enhancing Technologies},
  volume={2024},
  number={1},
  pages={314--329},
  year={2024},
  publisher={Privacy Enhancing Technologies Symposium Advisory Board},
  doi={10.56553/popets-2024-0018}
}

@article{gburzynskiRestrictiveAliasing2004,
  title =        {Fighting the Spam Wars: A Remailer Approach with
                  Restrictive Aliasing},
  author =       {Gburzynski, Pawel and Maitan, Jacek},
  journaltitle = {ACM Transactions on Internet Technology},
  volume =       {4},
  number =       {1},
  date =         {2004-02},
  pages =        {1--30},
  doi =          {10.1145/967030.967031},
}

@inproceedings{misloveOstra2008,
  title =        {Ostra: Leveraging Trust to Thwart Unwanted
                  Communication},
  booktitle =    {5th {USENIX} Symposium on Networked Systems Design and
                  Implementation ({NSDI} '08)},
  author =       {Mislove, Alan and Post, Ansley and Druschel, Peter and
                  Gummadi, Krishna P.},
  publisher =    {USENIX Association},
  date =         {2008},
  pages =        {15--30},
  url =
                  {https://www.usenix.org/legacy/event/nsdi08/tech/full_papers/mislove/mislove.pdf},
}

@inproceedings{basinOnPurpose2018,
  title =        {On Purpose and by Necessity: Compliance Under the
                  {GDPR}},
  booktitle =    {Financial Cryptography and Data Security},
  author =       {Basin, David and Debois, Søren and Hildebrandt, Thomas},
  editor =       {Meiklejohn, Sarah and Sako, Kazue},
  series =       {Lecture Notes in Computer Science},
  volume =       {10957},
  publisher =    {Springer},
  date =         {2018},
  pages =        {20--37},
  doi =          {10.1007/978-3-662-58387-6_2},
}

@article{truongGDPRBlockchain2020,
  title =        {{GDPR}-Compliant Personal Data Management: A
                  Blockchain-Based Solution},
  author =       {Truong, Nguyen Binh and Sun, Kai and Lee, Gyu Myoung and
                  Guo, Yike},
  journaltitle = {IEEE Transactions on Information Forensics and
                  Security},
  volume =       {15},
  date =         {2020},
  pages =        {1746--1761},
  doi =          {10.1109/TIFS.2019.2948287},
}

@article{bonattiSPECIAL2020,
  title =        {Machine Understandable Policies and {GDPR} Compliance
                  Checking},
  author =       {Bonatti, Piero A. and Kirrane, Sabrina and Petrova,
                  Iliana M. and Sauro, Luigi},
  journaltitle = {KI -- Künstliche Intelligenz},
  volume =       {34},
  number =       {3},
  date =         {2020},
  pages =        {303--315},
  doi =          {10.1007/s13218-020-00677-4},
}

@inproceedings{hublet2026lex,
  title = {{Lex}: Turning Laws into Enforceable Security Policies},
  author = {François Hublet and Jakob Merane and Jonas Degelo and Wei-En Hsieh and Srđan Krstić and David Basin},
  year = {2026},
  booktitle = {Proceedings of the 2026 {ACM SIGSAC} Conference on Computer and Communications Security},
  pages = {3205--3219},
  publisher = {Association for Computing Machinery},
  doi = {10.1145/3830454.3846777}
}

@inproceedings{koide-chatspamdetector,
  title =        {{ChatSpamDetector}: Leveraging Large Language Models
                  for Effective Phishing Email Detection},
  author =       {Koide, Takashi and Fukushi, Naoki and Nakano, Hiroki
                  and Chiba, Daiki},
  booktitle =    {Security and Privacy in Communication Networks
                  ({SecureComm} 2024)},
  series =       {LNICST},
  volume =       {629},
  publisher =    {Springer},
  date =         {2026},
  pages =        {297--319},
  doi =          {10.1007/978-3-031-94455-0_14},
}
